\documentclass[aps,prd,twocolumn,superscriptaddress,nofootinbib]{revtex4-2}

\usepackage{amsmath,amssymb}
\usepackage{graphicx}
\usepackage{hyperref}
\usepackage{bm}
\usepackage{subcaption}
\usepackage{multirow}

\begin{document}

\title{Effects of Bosonic Dark Matter on the Structural Properties of Quark Stars}

\author{Arunkarthiheyan Thiyagarajan}
\affiliation{National Institute of Technology Tiruchirappalli}

\author{Adithya Ramesh Odencheary}
\affiliation{National Institute of Technology Tiruchirappalli}

\author{Somnath Mukhopadhyay}
\affiliation{National Institute of Technology Tiruchirappalli}

\begin{abstract}
In the present work the mass-radius relationships, tidal deformabilities and radial stability analysis  of Strange Quark Stars (QS) admixed with strongly self-interacting bosonic dark matter (DM) are calculated. The Equation of States (EoS) of two phases of quark matter (QM) namely, the Strange Quark Matter (SQM) phase and the Color-Flavor-Locked (CFL) phase are taken for the QS. The DM is taken to be cold, asymmetric, non-annihilating, strongly self-interacting and bosonic in the form of Bose-Einstein Condensate (BEC). The DM is stabilized by taking the interactions to be repulsive. We assume BM and DM to be two separate fluids and no other interactions exist between them except gravity. The masses, radii, tidal deformabilities and radial stability criteria are calculated for three mass fractions of DM (1$\%$, 3$\%$ and 5$\%$) for both strongly and weakly interacting regimes and different masses of DM particles. 
\end{abstract}

\maketitle

\section{Introduction}

Ever since the first detection of the binary neutron star merger, GW170817 \cite{abbott2017gw170817}, gravitational wave (GW) astronomy and multi-messenger astrophysics has become potential sources to extract information about the internal structure of compact stars \cite{bauswein2017neutron} \cite{annala2018gravitational} \cite{hinderer2019distinguishing}.
\par
When densities beyond the nuclear saturation ($n_0=0.16 fm^{-3}$) are reached at the core of the neutron stars, phase transitions occur from hadronic to quark matter. According to the Bodmer-Witten's conjecture, the two predominant quark-related phases inside the neutron star are the coexisting hadronic-quark matter at a finite transition pressure and Strange Quark Matter(SQM). \par 
The study of Quark Stars begins by seeking the EoS of the SQM. Inside the star, quarks may be unpaired or paired forming a color super conducting state \cite{ferrer2021magnetic}. Most commonly used model for describing the SQM is the MIT Bag model, which treats quarks as quasi free particles confined in a "bag" and having fixed masses. The model also accounts for confinement and asymptotic freedom by making use of the external parameter, the bag energy $B_{Bag}$.

Compact stars could accumulate a sizeable amount of Dark Matter (DM) in their interior and surroundings. Due to high compactness, they can effectively trap DM particles, which alters the properties of the stars. Depending on the mass of the DM particles and self-interaction strength, DM may either form an extended halo or a dense core inside the star \cite{giangrandi2023effects}. Astrophysical observations can only measure the Baryonic Matter radius of the star and the DM halos are invisible for Astrophysical observations \cite{rafiei2022bosonic}. Observations of the Bullet Cluster also constrain the DM self-interaction cross section \cite{randall2008constraints}.
\par 
The presence of DM will also affect the tidal deformability parameters and merger dynamics \cite{ellis2018dark} \cite{bauswein2026stellar} \cite{raposo2019anisotropic} \cite{leung2022tidal}. The recent trends in analysing the GW signal do not directly account for DM. Inorder to understand the effects of DM on the properties of Quark stars, numerical-relativity simulations for different DM fractions, DM particle mass and self- interaction strengths are required \cite{ruter2023quasiequilibrium}.
DM particles are classified as symmetric or asymmetric depending on their particle -antiparticle asymmetry. Symmetric DM particles can be detected via X-ray, $\gamma$-ray or neutrino telescopes due to the process of self-annihilation. 
On the other hand, asymmetric DM doesn't undergo self-annihilation and gets accrued to the star. This model allows the bosonic DM to form Bose-Einstein Condensate (BEC) at zero temperature, which leads to the gravitational collapse of the bosonic DM to a black hole, which could potentially disrupt the star \cite{kouvaris2013not}. Bosonic DM has to be either self-interacting, decaying or self-annihilating \cite{bramante2013constraints}. Due to zero degeneracy pressure, a repulsive self-interaction is required by the asymmetric DM. Hence, if the DM contituent particles do not self-annihilate and are non-relativistic at freeze-out (Cold DM), the probability of their interaction with baryonic matter increases within the extreme densities found in Quark Stars.  
\par
The fraction of DM in the compact star depends on several factors which include the surrounding medium, the location of the star in the galaxy since DM density in the galactic center is many orders of magnitude greater than that in the arms. The amount of accumulated DM by a main sequence star in the galactic center during a spherically symmetric accretion scenario is $ 0.01\% $ . However, scenarios such as DM production during a supernova explosion or accretion of primordial DM clumps could lead to high DM fractions inside the star. We have extended our study upto $5\%$ DM fraction which requires any of the latter mechanisms.
\par
All interactions happen through an exchange of a mediator particle. In support of this statement, in our present study, we consider a vector interaction between the self-interacting asymmetric bosonic DM particles, mediated by a real $\omega-$field coupled to the scalar one. The considered model of self-interacting asymmetric DM is in agreement with the cold DM model, which rules out the cusp-core problem and is also consistent with the state of the art of modern cosmology.  We model DM-admixed quark stars by considering the mixed system of two fluids with different relative fractions.
\par
An integral part of this work is the calculation of the fundamental radial oscillation frequencies of the QM-DM admixed two-fluid stars for a relevant range of masses of the DM. We consider the cases of weak and strong self-interacting DM and also study how the total mass and radius of the admixed system are modified.
\par
The paper is organized as follows. In Section 2, we provide a detailed explanation about the Equation of State(EoS) of two phases of the quark star. Section 3 discusses the DM model that is used in the present study. In Section 4, we present the modified two fluid TOV equations, which is required for the calculation of the M-R relations. Section 5 and 6 discuss the methods used for the calculation of Tidal Deformability and Stability of the Quark Star. Section 7 presents the results of M-R, Tidal deformability and Stability of the admixed system.
We thereby conclude the paper in Section 8. Throughout the paper, we have utilized $ \hbar=c=G=1 $ unit system.

\section{Equation of State of Quark Matter}

\subsection{Strange Quark Matter Phase}

In this section, we formulate the equation of state (EoS) of strange quark matter (SQM) in a quark star, composed of up ($u$), down ($d$), and strange ($s$) quarks along with electrons ($e$). The system is described using the MIT bag model, which treats quarks as quasi-free particles confined within a finite region called the \textit{bag}. 
This model incorporates the principles of asymptotic freedom and particle confinement through the bag constant $B_{\mathrm{Bag}}$. The term $B_{\mathrm{Bag}}$ contributes to the total energy density but reduces the total pressure\cite{chodos1974baryon}. 

The masses and charges of the constituent particles are taken as:
\begin{align}
m_u &= 2.2~\text{MeV}, & e_u &= \frac{2}{3}e, \\
m_d &= 4.8~\text{MeV}, & e_d &= -\frac{1}{3}e, \\
m_s &= 95~\text{MeV},  & e_s &= -\frac{1}{3}e, \\
m_e &= 0.511~\text{MeV}.
\end{align}

The EoS is constructed by treating all constituent particles as a relativistic free Fermi gas at zero temperature.

The relativistic energy of a fermion species $k$ is given by:
\begin{equation}
E_k = \sqrt{p^2 c^2 + m_k^2 c^4},
\end{equation}
where $p$ is the momentum, $c$ is the speed of light, $m_k$ is the mass of the fermion, and $k = u, d, s, e$.

For fermions, the phase-space distribution includes a spin degeneracy factor $2$. Thus, the number of available states per unit volume with momentum between $p$ and $p + dp$  is given by:
\begin{equation}
n_p \, d^3p = \frac{8\pi p^2}{h^3} \, dp
\end{equation}
The number density of the fermion becomes
\begin{equation}
n_k = \int_0^{p_F^k} n_p \, d^3p = \frac{(p_F^k)^3}{\pi^2 \hbar^3}
\end{equation}
The energy density of the fermion becomes
\begin{equation}
\epsilon_k = \int_0^{p_F^k} E_k \, n_p \, d^3p= \frac{8\pi}{h^3} \int_0^{p_F^k}\,\sqrt{p^2 c^2 + m_k^2 c^4} \ p^2 dp\\
\end{equation}
Changing variables to  $x = \frac{p_F^k}{m_k c}$ yields
\begin{equation}
\epsilon_k = \frac{g_k m_k^4 c^5}{8\pi^2 \hbar^3} \, X_k(x)
\end{equation}
where
\begin{equation}
    X_k(x) = \left[ x \sqrt{1 + x^2} (1 + 2x^2) - \ln \left( x + \sqrt{1 + x^2} \right) \right]
\end{equation}
The pressure of the fermions are given as
\begin{equation}
    P_k = \frac{1}{3} \int_0^{p_F^k} {p v} n_p \, d^3p = \frac{1}{3} \int_0^{p_F^k} \frac{p^2 c^2}{E_k} n_p \, d^3p
\end{equation}
where $ v =  \frac{p c^2}{E_k} $ is the particle velocity. Hence, the pressure can be further simplified as 
\begin{equation}
    P_k = \frac{g_k m_k^4 c^5}{24\pi^2 \hbar^3} \, \phi(x_F^k)
\end{equation}
where
\begin{equation}
    \phi(x_F^k) = \left[ x \sqrt{1 + x^2} \left( \frac{2x^2}{3} - 1 \right) + \ln \left( x + \sqrt{1 + x^2} \right) \right]
\end{equation}
The term $g_k$ accounts for the color degeneracy, which takes the value 3 for every quark species and 1 for the electron. Hence, the total energy density and pressure of the strange quark matter phase within the MIT Bag model is given by
\begin{equation}
\epsilon_{\mathrm{QM}} = \sum_{k=u,d,s,e} \epsilon_k + B_{\mathrm{Bag}}
\end{equation}
\begin{equation}
\ P_{\mathrm{QM}} = \sum_{k=u,d,s,e} \ P_k - B_{\mathrm{Bag}}
\end{equation}
To ensure stellar equilibrium of the SQM inside the quark star, the system must satisfy the conditions of $\beta$ equilibrium, charge neutrality and total baryon number density ($n_B$) \cite{felipe2008magnetized}
\begin{align}
    \mu_u + \mu_e = \mu_d = \mu_s, \\
    \frac{2}{3} n_u - \frac{1}{3} (n_d + n_s - n_e =0, \\
    n_B= \frac{1}{3} (n_u + n_d + n_s)
\end{align}
where $\mu_i$ corresponds to the fermionic chemical potential where $i=u,d,s,e$.
In this work, the value for the bag constant $B_{\mathrm{Bag}}$ is fixed to be $55 MeV/fm^3$ which represents the vacuum energy difference between the perturbative and non-perturbative QCD vacua.
\subsection{Color Flavor Locked Phase}
At low temperature and very high density, attractive interactions between quarks near the Fermi surface lead to the formation of Cooper pairs, analogous to electron pairing in conventional superconductors. In QCD, this pairing is mediated by gluon exchange. At sufficiently high density, quarks condense into a bosonic state\cite{goswami2023new}. In Color Flavor Locked (CFL) phase, the baryon number density ($n_B$) is assumed to be equal to the number density of each quark flavor. This condition arises from the minimization of the system’s energy while ensuring both key characteristics of the color and electric charge neutrality of the CFL phase. Due to this perfect charge balance among quarks, electrons are not present in the CFL phase. The charge neutrality condition for the CFL phase is given as \cite{perez2011compact} \cite{manreza2015anisotropic}:
\begin{align}
n_u^{\mathrm{CFL}} = n_d^{\mathrm{CFL}} = n_s^{\mathrm{CFL}}=n_B \\
n_u + \frac{2 \Delta^2 \mu_B}{\pi^2} = n_d + \frac{2 \Delta^2 \mu_B}{\pi^2} = n_s + \frac{2 \Delta^2 \mu_B}{\pi^2} = n_B
\end{align}
where $n_u,n_d,n_s$ are the number density of quarks given by equation (7). The term $\frac{2 \Delta^2 \mu_B}{\pi^2}$ comes from the pairing energy of the CFL phase. 
Hence, the equation of state of the CFL phase is given by
\begin{equation}
\epsilon_{\mathrm{CFL}} = \sum_{k=u,d,s,} \epsilon_k + B_{\mathrm{Bag}} - \frac{3 \Delta^2 \mu_B}{\pi^2}
\end{equation}
\begin{equation}
\ P_{\mathrm{CFL}} = \sum_{k=u,d,s,} P_k - B_{\mathrm{Bag}} + \frac{3 \Delta^2 \mu_B}{\pi^2}
\end{equation}
The last term $\frac{3 \Delta^2 \mu_B}{\pi^2}$ in the equation of state represents the free energy cost associated with quark pairing, which is compensated by the formation of cooper pairs and $\Delta$ represents the pairing gap parameter. The quantity $\mu_B =\frac{\mu_u + \mu_d + \mu_s}{3} $ represents the chemical potential of baryons. In this work, we have considered two values of pairing gap parameter, $\Delta=30MeV$ and $\Delta=50MeV $.
$\newline$
Due to the mass differences among the quark flavors (up, down and strange), the Fermi momenta of the quarks are no longer equal. This imbalance leads to a Fermi surface mismatch, denoted as $\delta_{\mu}$, which quantifies the difference between the Fermi
surfaces of different quark species. In color-superconducting phase like the CFL phase, maintaining stable pairing requires this mismatch to remain smaller than the pairing gap $\Delta$, i.e., the
condition is $\delta_{\mu} = \frac{m_s^2}{2 \mu} < \Delta$ must be satisfied to ensure that
quark pairs can still form coherently across mismatched Fermi surfaces \cite{alford2004dense}. Our numerical analysis confirms that this stability condition holds throughout the range of parameters considered, thereby supporting the existence of
a stable CFL phase.

\section{Equation of State of Dark Matter}
Following the formalism presented in \cite{giangrandi2023effects}, we consider a model of cold, asymmetric, non-annihilating, strongly self-interacting, bosonic DM. Cold bosonic DM exists as Bose-Einstein Condensate (BEC), which in the absence of interactions has vanishing pressure and is thus unstable against gravitational compression. The DM is stabilized by taking the interactions to be repulsive.  The minimal Lagrangian describing this model is 

\begin{equation}
\begin{split}
\mathcal{L} =
&(D_\mu \chi)^\ast (D^\mu \chi)
- m_\chi^2 \chi^\ast \chi \\
&- \frac{1}{4}\Omega_{\mu\nu}\Omega^{\mu\nu}
+ \frac{1}{2}m_\omega^2 \omega_\mu \omega^\mu ,
\end{split}
\label{eq:lagrangian}
\end{equation}
where, $m_\chi$ and $m_\omega$ denote the masses of the DM particle and the interaction mediator respectively. The complex scalar field $\chi$ represents the DM particles, while the real vector field $\omega_\mu$ corresponds to the mediator responsible for the repulsive interactions. The covariant derivative is defined as
$D_\mu = \partial_\mu - i g \omega_\mu ,$
with $g$ being the corresponding Yukawa gauge coupling constant.  
$\Omega_{\mu\nu} = \partial_\mu \omega_\nu - \partial_\nu \omega_\mu$ is the field strength tensor of the vector field.

The EoS derived from Equation (\ref{eq:lagrangian}) is 
\begin{align}
p_\chi &=
\frac{m_I^2}{4}
\left(
m_\chi^2
-
\mu_\chi \sqrt{2m_\chi^2 - \mu_\chi^2}
\right),
\label{eq:EoS_p}
\\[6pt]
\varepsilon_\chi &=
\frac{m_I^2}{4}
\left(
\frac{\mu_\chi^3}
{\sqrt{2m_\chi^2 - \mu_\chi^2}}
-
m_\chi^2
\right),
\label{eq:EoS_e}
\end{align}
for $\mu_\chi \in [m_\chi, \sqrt{2}m_\chi]$. For $\mu_\chi \in [0, m_\chi]$, one obtains $p_\chi = \varepsilon_\chi = 0$ . In this formulation,  chemical potential 
$\mu_\chi$ serves as the independent thermodynamic variable, while $p_\chi$ and $\varepsilon_\chi$ denote the pressure and energy density of the DM BEC respectively. 
The parameter $m_I = m_\omega/g$ is the effective mass of the force mediator and it can be taken as a measure of the self-interaction strength.

A noteworthy feature of this EoS is that, in the limit $\mu_\chi \to \sqrt{2}m_\chi$, the energy density diverges ($\epsilon_\chi \to \infty$), but pressure saturates at a finite value $p_\chi \to m_I^2m_\chi^2/4$. Consequently, high density configurations of bosonic DM are unstable at any strength of repulsive interaction.

\begin{figure}[ht]
    \centering
    \begin{subfigure}[b]{\columnwidth}
        \centering
        \includegraphics[width=1\columnwidth]{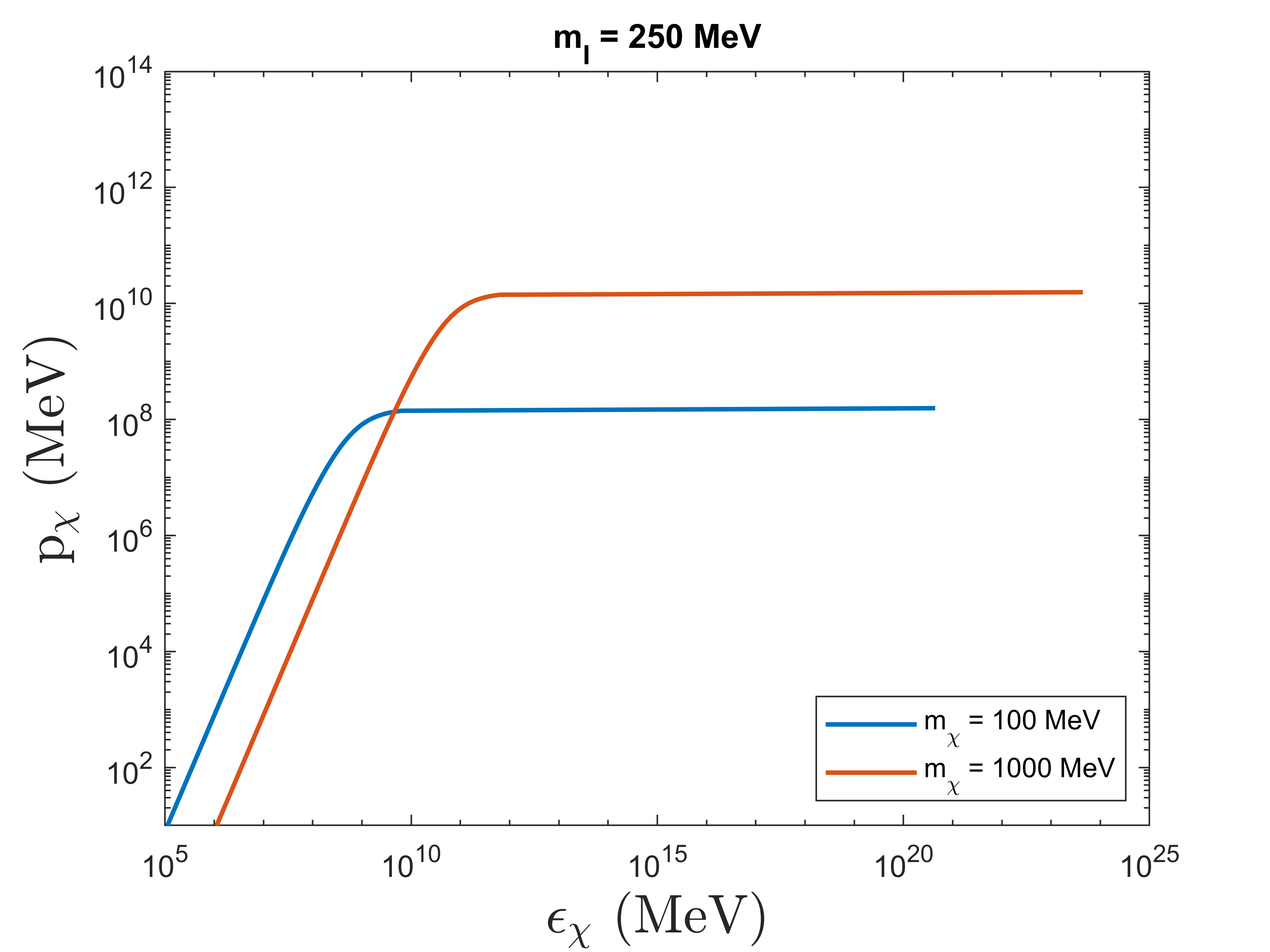}
        \caption{Strongly interacting DM, $m_I = 250$ MeV}
        \label{fig:EoS_mI_250}
    \end{subfigure}
    
    \vspace{0.3cm}
    
    \begin{subfigure}[b]{\columnwidth}
        \centering
        \includegraphics[width=1\columnwidth]{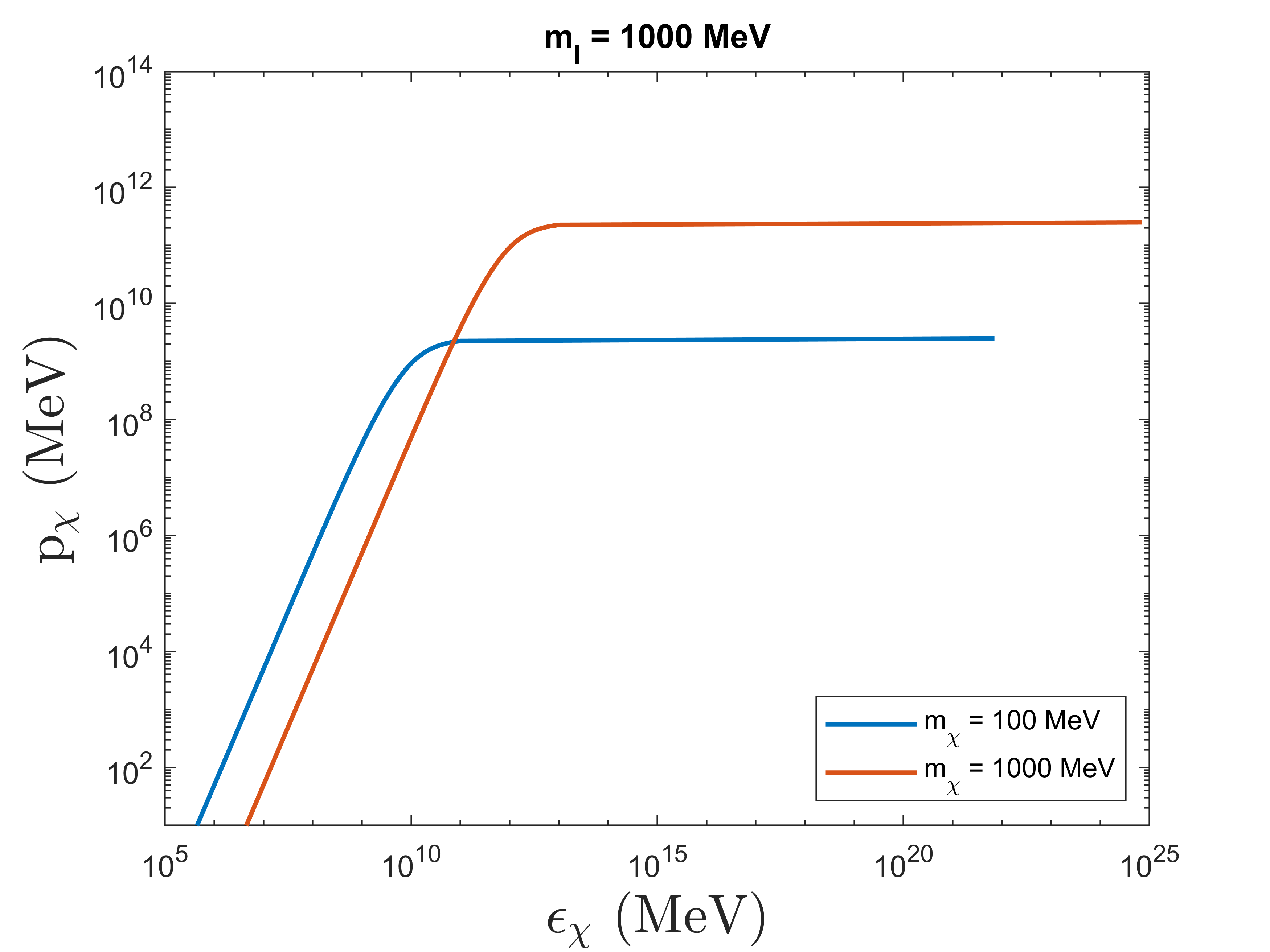}
        \caption{Weakly interacting DM, $m_I = 1000$ MeV}
        \label{fig:EoS_mI_1000}
    \end{subfigure}
    
    \caption{DM pressure as a function of energy density for different particle masses and interaction strengths.}
    \label{fig:combined}
\end{figure}

Observational data on the colliding clusters of galaxies 1E 0657-56 (the Bullet Cluster) provides stringent constraints on the DM scattering cross-section $\sigma_\chi$, which governs the strength of DM self-interactions. At a 68\% confidence interval, this constraint is found to be \cite{randall2008constraints}
\begin{equation}
\frac{\sigma_\chi}{m_\chi} < 1.25 \ \mathrm{cm^2\,g^{-1}} .
    \label{eq:constraint_sigma}
\end{equation}
Imposing this constraint on Equations (\ref{eq:EoS_p}) and (\ref{eq:EoS_e}) the dark matter scattering cross-section per unit mass is given by \cite{giangrandi2023effects},
\begin{equation}
    \frac{\sigma_\chi}{m_\chi} = \frac{2 m_\chi}{\pi m_I^4},
    \label{eq:sigma_mI_relation}
\end{equation}
which leads to the following lower bound on $m_I$,
\begin{equation}
    m_I \, [\mathrm{MeV}] > 18.24 \, \sqrt[4]{m_\chi \, [\mathrm{MeV}]}
    \label{eq:constraints_mI}
\end{equation}

Guided by Equation \ref{eq:constraints_mI}, to understand the impact of each parameter, we consider two values of DM particle masses spanning from light to heavy regimes: $m_\chi = 0.1 \text{ GeV}$ and $1  \text{ GeV}$. For each case we examine both strongly and weakly interacting scenarios, characterized by ($m_I = 250 \text{ MeV}$) and ($m_I = 1 \text{ GeV}$) respectively. Figure (\ref{fig:EoS_mI_250}) shows the DM pressure as function of its energy density for the two values of DM particle mass for the strongly interacting case ($m_I = 250$ MeV) and Figure (\ref{fig:EoS_mI_1000}) shows the same plots for the weakly interacting case ($m_I = 1$ GeV). 

\section{Stellar Structure of the Admixed System }
We assume the DM to be self-interacting and no interaction exists between BM and DM, except through gravity. Recent DM direct detection experiments has validated this assumption, by showing that the DM-BM cross section is many orders of magnitude smaller than the nuclear cross section, $\sigma_\chi \sim 10^{-45}\,\text{cm}^2 \ll \sigma_N \sim 10^{-24}\,\text{cm}^2$. \cite{clowe2006direct} \cite{randall2008constraints}

The system of TOV equations is given by
\begin{align}
    \frac{dm_i}{dr}=4\pi r^2\epsilon_i \\
    \frac{dp_i}{dr} = -(p_i + \epsilon_i) \frac{d\nu}{dr}\\
    \frac{d\nu}{dr}=\frac{m+4\pi r^3P}{r(r-2m)} 
    \end{align}
the subscript i refers to either DM or QM, $m$ refers to the total mass, $ m = m_{QM}(R_{QM}) + m_{DM}(R_{DM})$, P refers to the total pressure $P= p_{QM} + p_{DM}$ and the radii are evaluated using the condition $ P(R)=0 $. The boundary condition for the metric function $\nu(r)$ comes from ensuring that it matches the Schwarzschild metric outside the QM core in the admixed star, which is given by 
\begin{align}
\nu(R_{QM})= ln\left( 1- \frac{2(M_{QM} + m_{DM}(R_{QM}))}{R_{QM}} \right)
\end{align}
After obtaining the total mass, the mass fraction of the DM is evaluated by the relation $f_\chi = \frac{m_D}{m}$.
\cite{rafiei2022bosonic} showed that the chemical potentials of DM and BM are proportional to each other. 
\begin{align}
    \mu_\chi = \left( \frac{\mu_\chi}{\mu_B} \right)_{r=0} \, \mu_B
\end{align}
We calculate the M-R relations for the DM admixed Quark Star by solving the TOV equations with the boundary conditions and also by taking into account the relation between the chemical potentials. We have calculated the mass-radius relations for different values of the dark matter mass fraction 
$f_\chi = 1\%,\ 3\%,\ \text{and } 5\%$, 
for dark matter particle masses 
$m_\chi = 100\ \text{and } 1000~\mathrm{MeV}$, 
and for interaction mass parameters 
$m_I = 250~\mathrm{MeV}$ and $1000~\mathrm{MeV}$. To better understand the impact of each parameter on the stellar structure, we studied the effect of DM on SQM as well as the CFL phases of the Quark Star.
In the considered model, the DM energy density diverges at finite pressure, since $\mu_\chi = \sqrt{2}\, m_\chi $ and the DM collapses under the Schwarzschild radius, forming a black hole. 
\section{Tidal Deformability} The tidal deformability $\lambda$ is a physical quantity that measures the induced quadrupole moment, $Q_{ij}$, of a star due to a static external quadrupolar tidal field $\epsilon_{ij}$, given by the relation $Q_{ij} = -\lambda \epsilon_{ij}$. For a particular stellar configuration of mass $M$ and radius $R$, the tidal deformability can be expressed through the Love number $k_2$ as \begin{equation} \lambda = \frac{2}{3} k_2 R^5. \end{equation} The radius $R$ denotes the outermost radius, i.e., the Quark Star radius for a Dark Matter core or the Dark Matter radius for a Quark Matter core. The quantity $k_2$ can be evaluated from \begin{equation} \begin{aligned} k_2 ={}& \frac{8C^5}{5}(1-2C)^2 [2+2C(y_R-1)-y_R] \\ &\times \Bigg[ 2C[6-3y_R+3C(5y_R-8)] \\ &\quad +4C^3[13-11y_R+C(3y_R-2) +2C^2(1+y_R)] \\ &\quad +3(1-2C)^2[2-y_R+2C(y_R-1)] \ln(1-2C) \Bigg]^{-1}. \end{aligned} \end{equation}
where C represents the compactness, which is given by $(M_{QM} + M_{DM})/max(R_{QM},R_{DM})$. The term $y_R = y(R)$ is obtained by solving the following equations along with the TOV equations
\begin{equation}
r\frac{dy(r)}{dr} + y^2(r) + y(r)F(r) + r^2Q(r) = 0
\end{equation}
where
\begin{equation}
F(r) =
\frac{
r - 4\pi r^3
\left[
(\epsilon_{\mathrm{QM}}+\epsilon_{\mathrm{DM}})
-(p_{\mathrm{QM}}+p_{\mathrm{DM}})
\right]
}{
r-2(m_{\mathrm{QM}}+m_{\mathrm{DM}})
}
\end{equation}

\begin{equation}
\begin{aligned}
Q(r) &= \frac{4\pi r}
{r-2(m_{\mathrm{QM}}+m_{\mathrm{DM}})}
\Bigg[
5(\epsilon_{\mathrm{QM}}+\epsilon_{\mathrm{DM}})
+9(p_{\mathrm{QM}}+p_{\mathrm{DM}})\\
&\quad+
\frac{\epsilon_{\mathrm{QM}}+p_{\mathrm{QM}}}{c_{s,\mathrm{DM}}^2}
+\frac{\epsilon_{\mathrm{DM}}+p_{\mathrm{DM}}}{c_{s,\mathrm{DM}}^2}
-\frac{6}{4\pi r^2}\Bigg]\\
&\quad-4\left(
\frac{
(m_{\mathrm{QM}}+m_{\mathrm{DM}})
+4\pi r^3(p_{\mathrm{QM}}+p_{\mathrm{DM}})
}{
r^2\left(1-\dfrac{2(m_{\mathrm{QM}}+m_{\mathrm{DM}})}{r}\right)
}
\right)^2
\end{aligned}
\end{equation}
where $c_s^2 = \frac{dp}{d\epsilon}$ and the initial condition for y is given by y(r=0)=2.
It should also be noted that Quark Stars have finite energy density at the surface. DM halo configurations arises scenarios similar to first-order phase transition at constant pressure, thereby making $\frac{d\epsilon}{dp}$ discontinuous. Hence, $\frac{d\epsilon}{dp}$ is modified as follows \cite{yang2025impact}.
\begin{equation}
\frac{d\epsilon}{dp}
=
\frac{1}{c_s^2}
=
\left.\frac{d\epsilon}{dp}\right|_{p\neq p_d}
+
\Delta \epsilon \,\delta(p-p_d)
\end{equation}
The term $\Delta \epsilon \,\delta(p-p_d)$ results in an extra term in the solution of y(r), which is given by
\begin{equation}
y(r_d^+) - y(r_d^-)
=
-\frac{4\pi r_d^3 \Delta\epsilon}
{m(r_d)+4\pi r_d^3 p(r_d)}
\end{equation}
where $r_d$ is the point of discontinuity. $r_d^+$ and $r_d^-$ represent the points at infinitesimal distance from $r_d$ in opposite directions. $\Delta\epsilon$ is the energy density at the point of discontinuity.

\section{Pulsations of Quark Matter Core in the Dark Matter Background}
S. Chandrashekar first formulated that the radial pulsations of one fluid compact stars can be arranged as a Sturm-Liouville problem, in which the eigen values are the eigen frequencies squared and eigen functions are the radial Lagrangian displacements. In order to suit the present study, these equations are appropriately modified to a pair of first-order differential equations for each of the Lagrangian variables with more intuitive boundary conditions.
The dynamical stability analysis of admixed stars using the full two fluid formalism of references \cite{leung2012equilibrium}\cite{kain2020radial} would produce unified oscillation frequencies for the entire admixed star. However, the calculation involved behind this formalism is computationally expensive and time consuming. 
In the present work, we independently solve the radial oscillation equations for the QM core while keeping the DM at rest but still coupled through the coefficients entering in the equations, which is more in line with\cite{leung2012equilibrium}. Thus, radial oscillations of each 'one fluid' star can be associated to a set of oscillation equations coupled by the total pressures, energy densities, polytropic indices and metric functions.
The formalism used in the present study is more aligned to the formalism of\cite{gondek1997radial}. The two main quantities that describes the pulsations are the relative radial displacement $\xi = \Delta r / r$ (where $\Delta r$ is the relative displacement of the matter element) and the Lagrangian perturbation pressure $\Delta p$, which are assumed to have harmonic dependence $ \propto e^{iwt} $. These quantities are obtained from the following system of equations.
\begin{align}  
\frac{d\xi}{dr}
=
-\frac{1}{r}
\left(
3\xi
+
\frac{\Delta p}
{\Gamma p}
\right)
- \frac{dp}{dr}
\frac{\xi}
{p+\epsilon}
\end{align}

\begin{align}
\frac{d\Delta p}{dr}
={}&
\xi
\left[
\omega^2 e^{\lambda-\nu}
(p+\epsilon)r
-4\frac{dp}{dr}
\right]
\\
&+
\xi
\left[
\left(\frac{dp}{dr}\right)^2\frac{r}
{p+\epsilon}
-
8\pi e^\lambda
(p+\epsilon)
pr
\right]
\\
&+
\Delta p
\left[
\frac{dp}{dr}
\frac{1}
{p+\epsilon}
-
4\pi
(p+\epsilon)
r e^\lambda
\right]
\end{align}
where $\omega$ represents the dimensionless oscillation frequency and $\Gamma$ is the adiabatic index given by
\begin{align}
    \Gamma = \left( 1 + \frac{\epsilon}{p} \right) \left(\frac{\partial p}{\partial \epsilon}\right)
\end{align}
The metric function $\lambda(r)$ is obtained from $$\lambda(r) = - ln (1- 2(m_{\mathrm{QM}} (r) + m_{\mathrm{DM}} (r) )/ r)$$ with boundary condition $\lambda(R_{\mathrm{QM}})=-\nu(R_{\mathrm{QM}})$.
Since, the pressure at the QM surface is zero (with eigen function $\xi$ normalized to 1) and for demanding smoothness at the centre, we have the following boundary conditions
\begin{align}
    (\Delta p)_{{surface}}=0 
\end{align}
\begin{align}
    (\Delta p)_{{centre}}= -3 ( \xi \Gamma p)_{centre}
\end{align}
respectively.

\section{Results}
\subsection{Mass-Radius Relations}

\begin{figure*}[p]
    \centering

    % Row 1
    \begin{subfigure}[t]{0.32\textwidth}
        \centering
        \includegraphics[width=\linewidth]{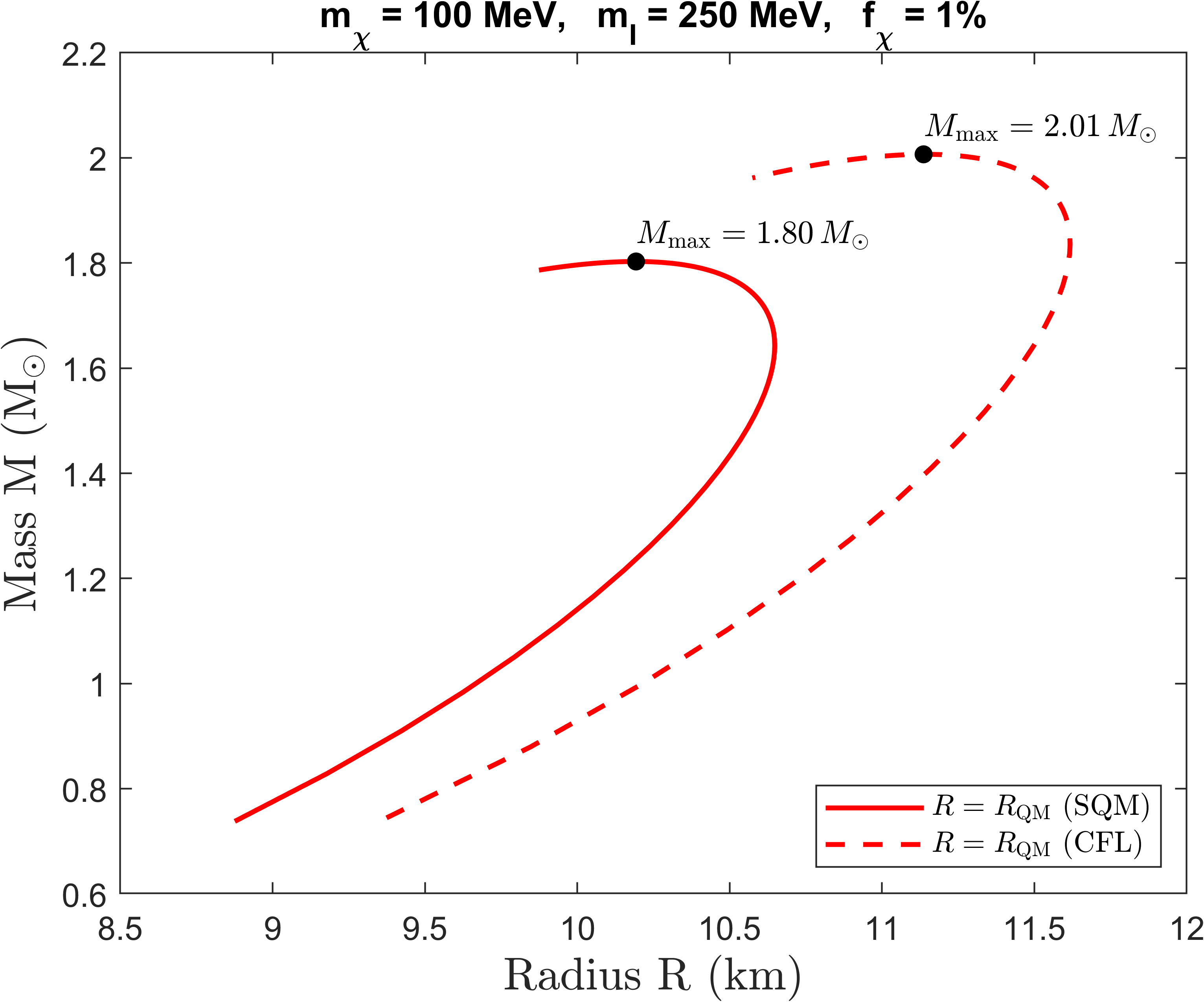}
        \caption{}
        \label{fig:MR1}
    \end{subfigure}
    \hfill
    \begin{subfigure}[t]{0.32\textwidth}
        \centering
        \includegraphics[width=\linewidth]{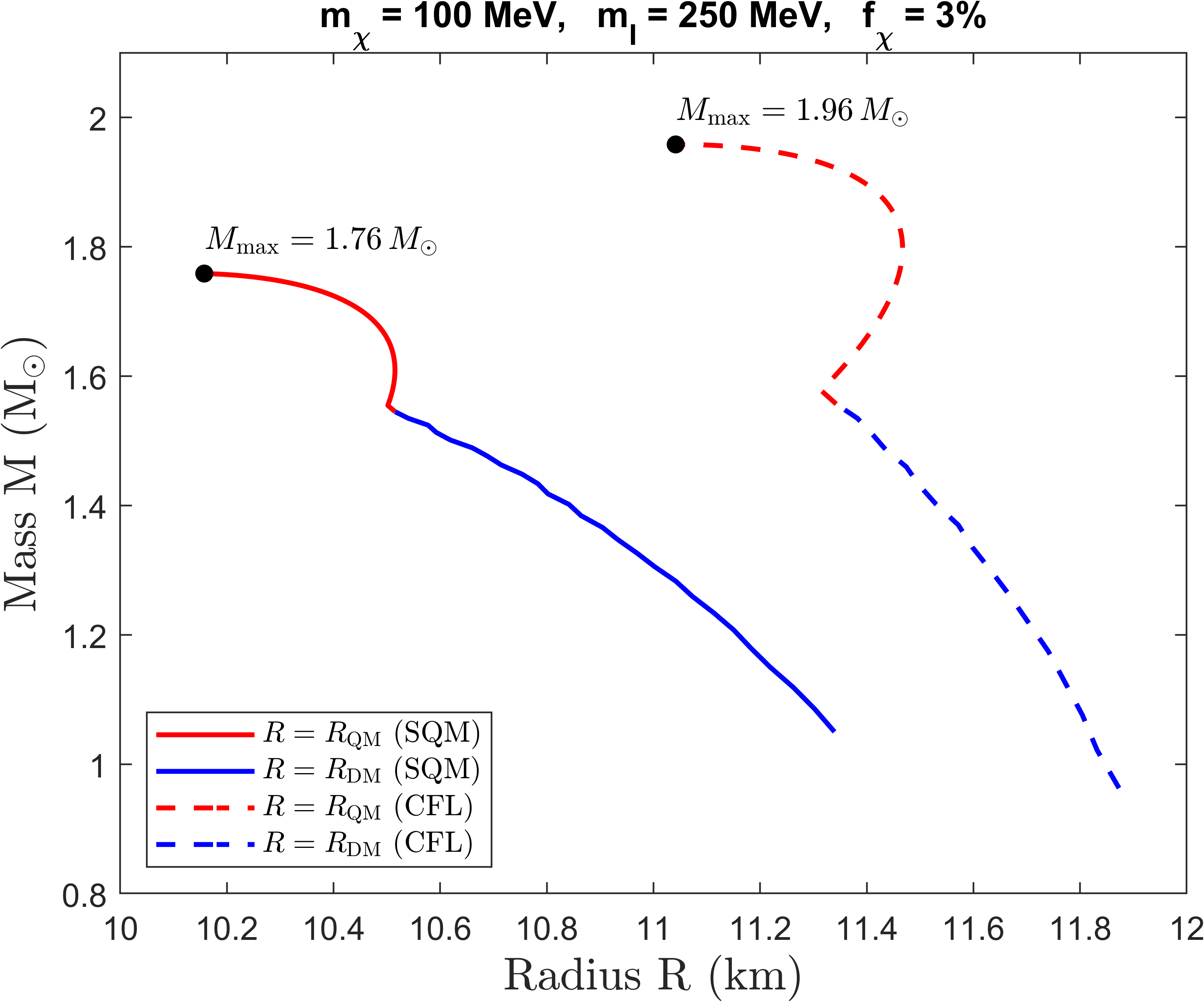}
        \caption{}
        \label{fig:MR2}
    \end{subfigure}
    \hfill
    \begin{subfigure}[t]{0.32\textwidth}
        \centering
        \includegraphics[width=\linewidth]{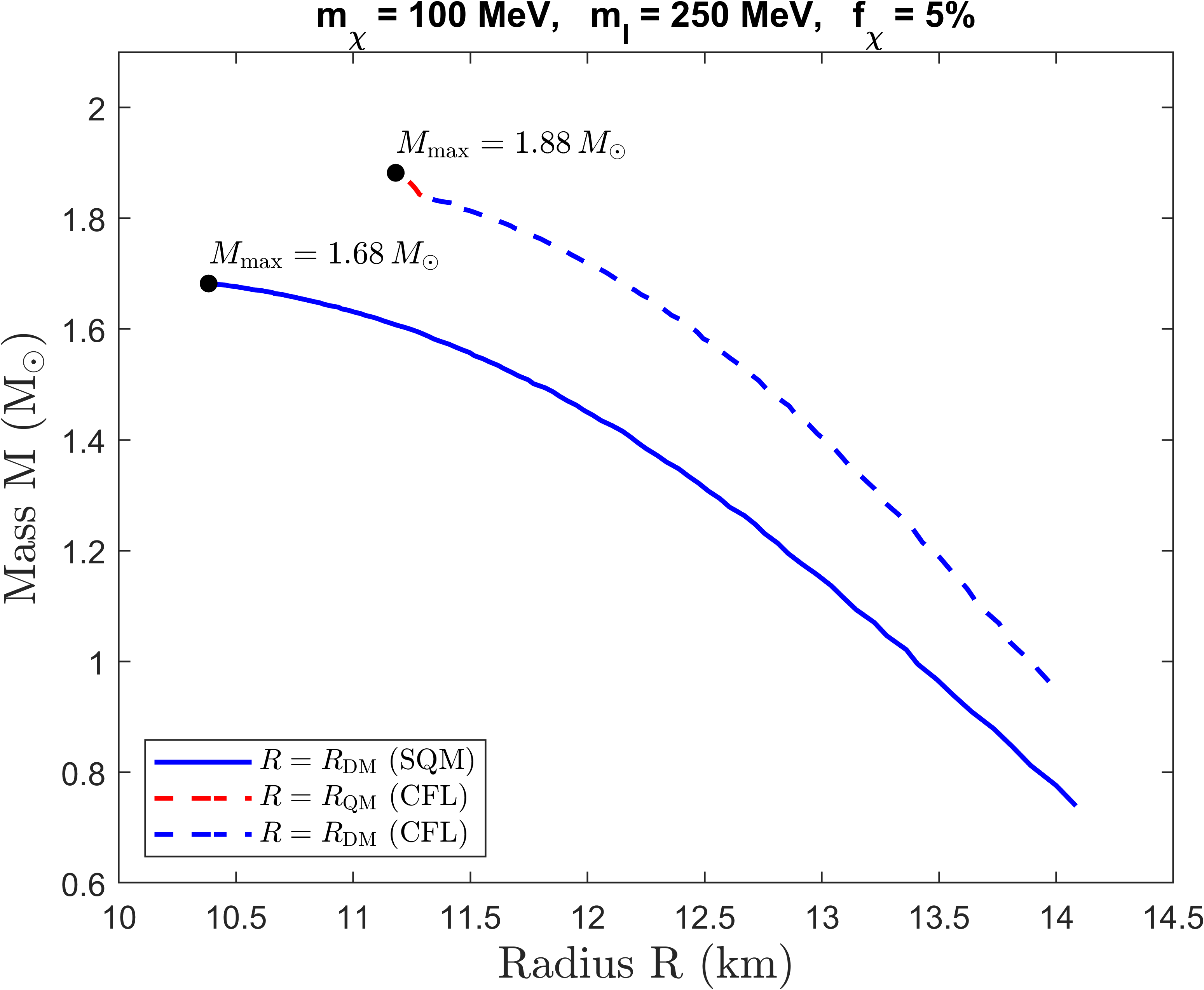}
        \caption{}
        \label{fig:MR3}
    \end{subfigure}

    \vspace{0.5em}

    % Row 2
    \begin{subfigure}[t]{0.32\textwidth}
        \centering
        \includegraphics[width=\linewidth]{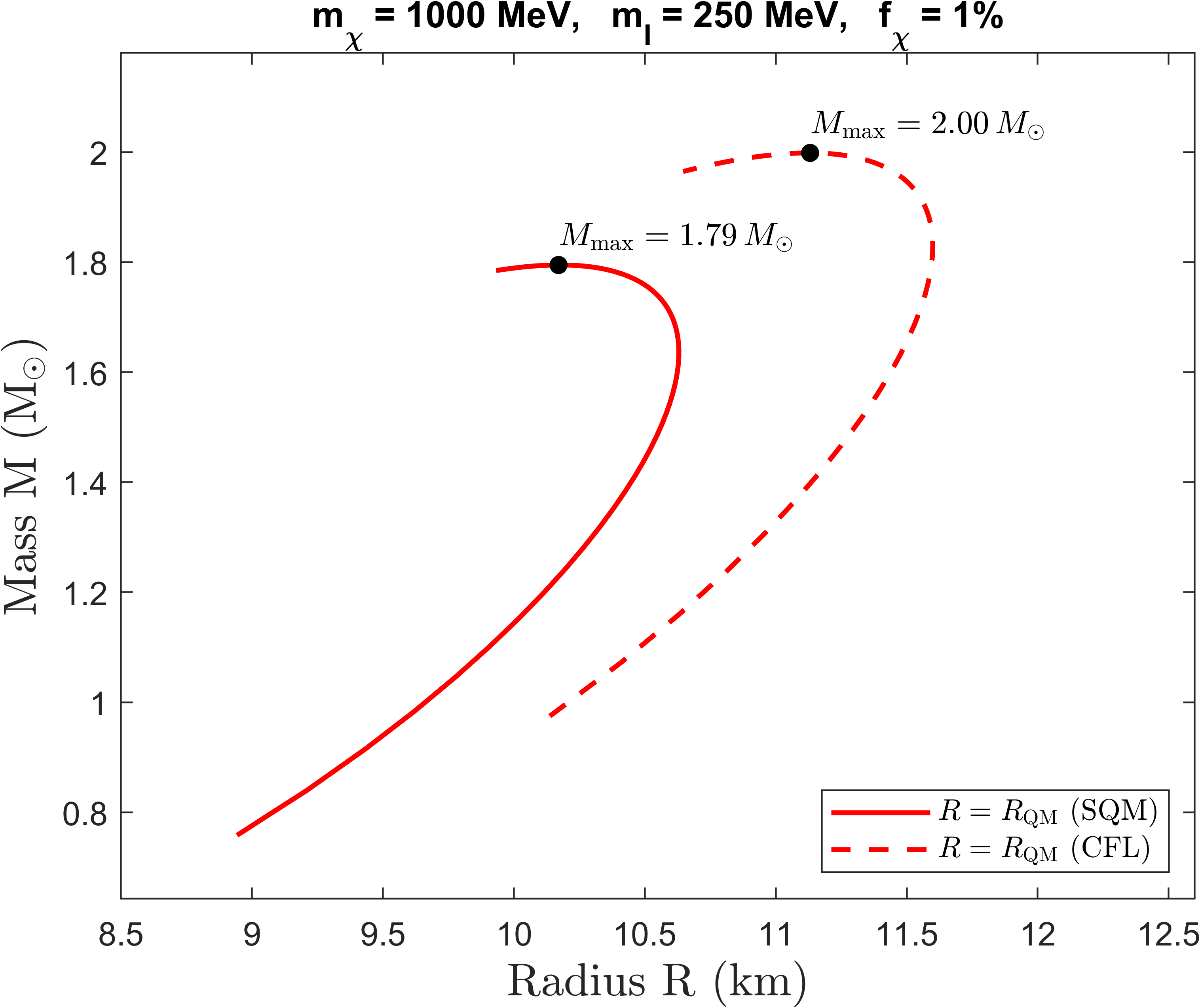}
        \caption{}
        \label{fig:MR4}
    \end{subfigure}
    \hfill
    \begin{subfigure}[t]{0.32\textwidth}
        \centering
        \includegraphics[width=\linewidth]{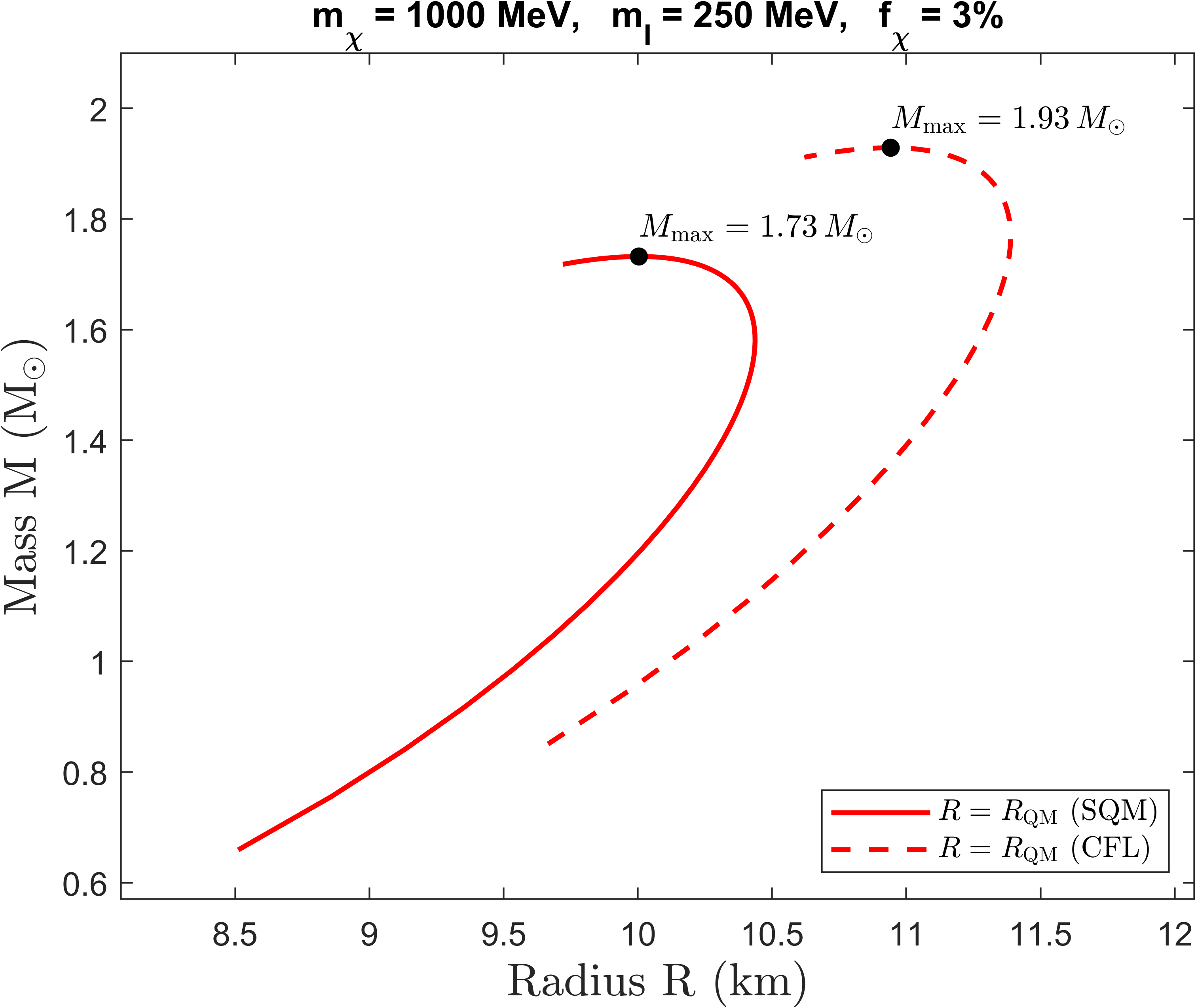}
        \caption{}
        \label{fig:MR5}
    \end{subfigure}
    \hfill
    \begin{subfigure}[t]{0.32\textwidth}
        \centering
        \includegraphics[width=\linewidth]{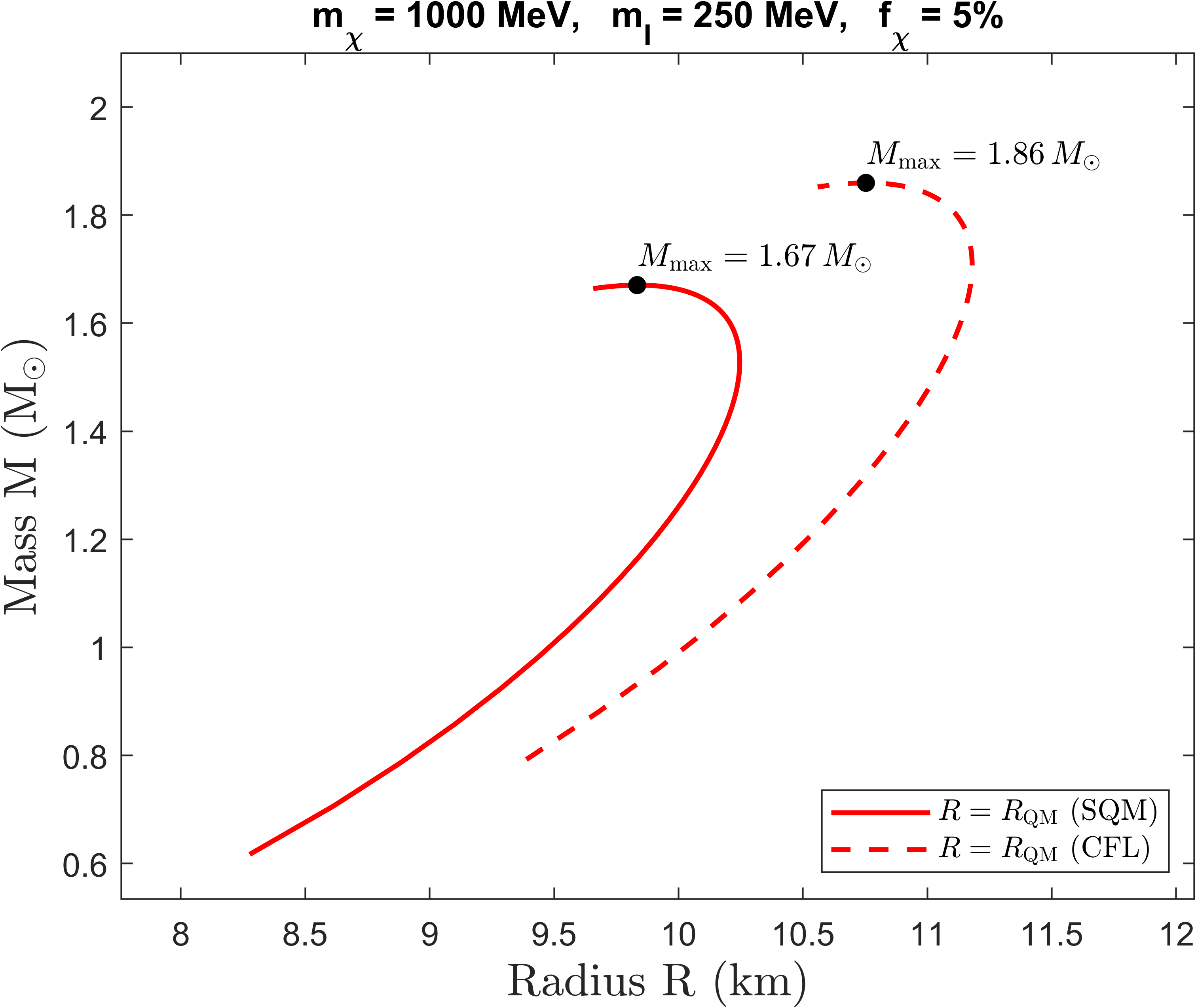}
        \caption{}
        \label{fig:MR6}
    \end{subfigure}

    \caption{Mass-radius relations of dark-matter-admixed quark stars for
    $m_I=250$ MeV, considering the different values of $m_\chi$ and
    $f_\chi$.}
    \label{fig:MR_250}
\end{figure*}

\begin{figure*}[t]
    \centering

    % Row 1
    \begin{subfigure}{0.31\textwidth}
        \includegraphics[width=\linewidth]{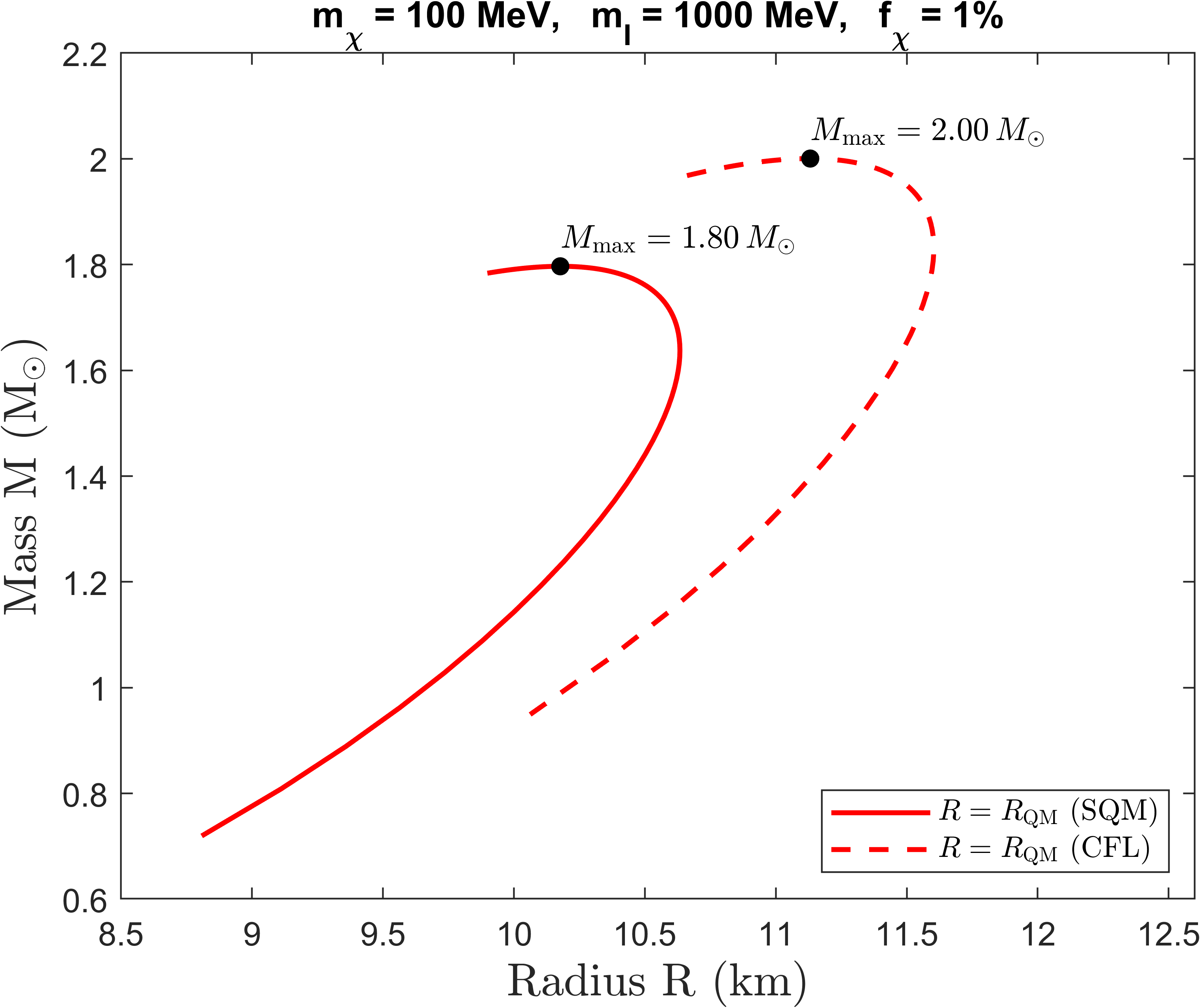}
        \caption{}
        \label{fig:MR10}
    \end{subfigure}
    \hfill
    \begin{subfigure}{0.31\textwidth}
        \includegraphics[width=\linewidth]{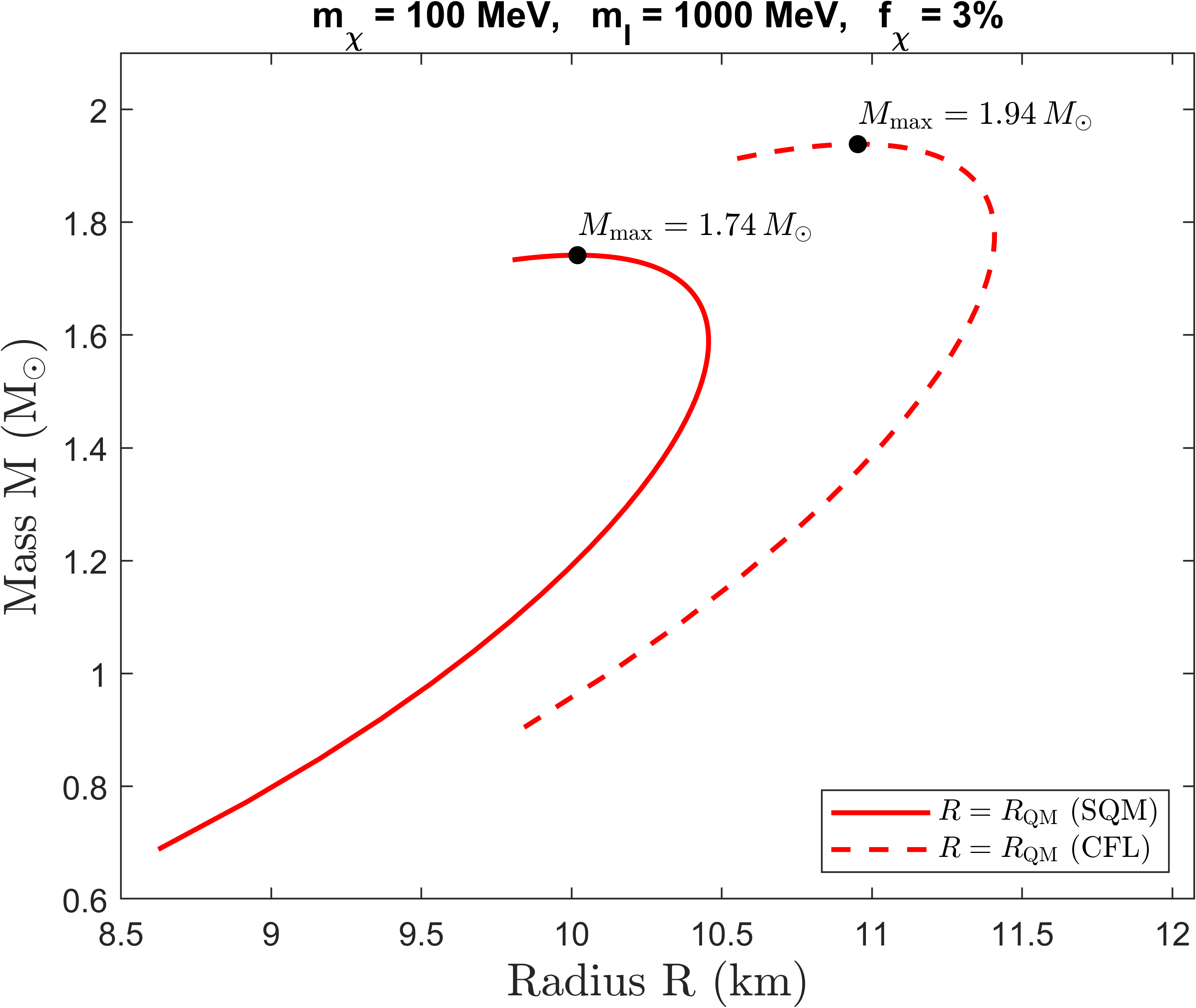}
        \caption{}
        \label{fig:MR11}
    \end{subfigure}
    \hfill
    \begin{subfigure}{0.31\textwidth}
        \includegraphics[width=\linewidth]{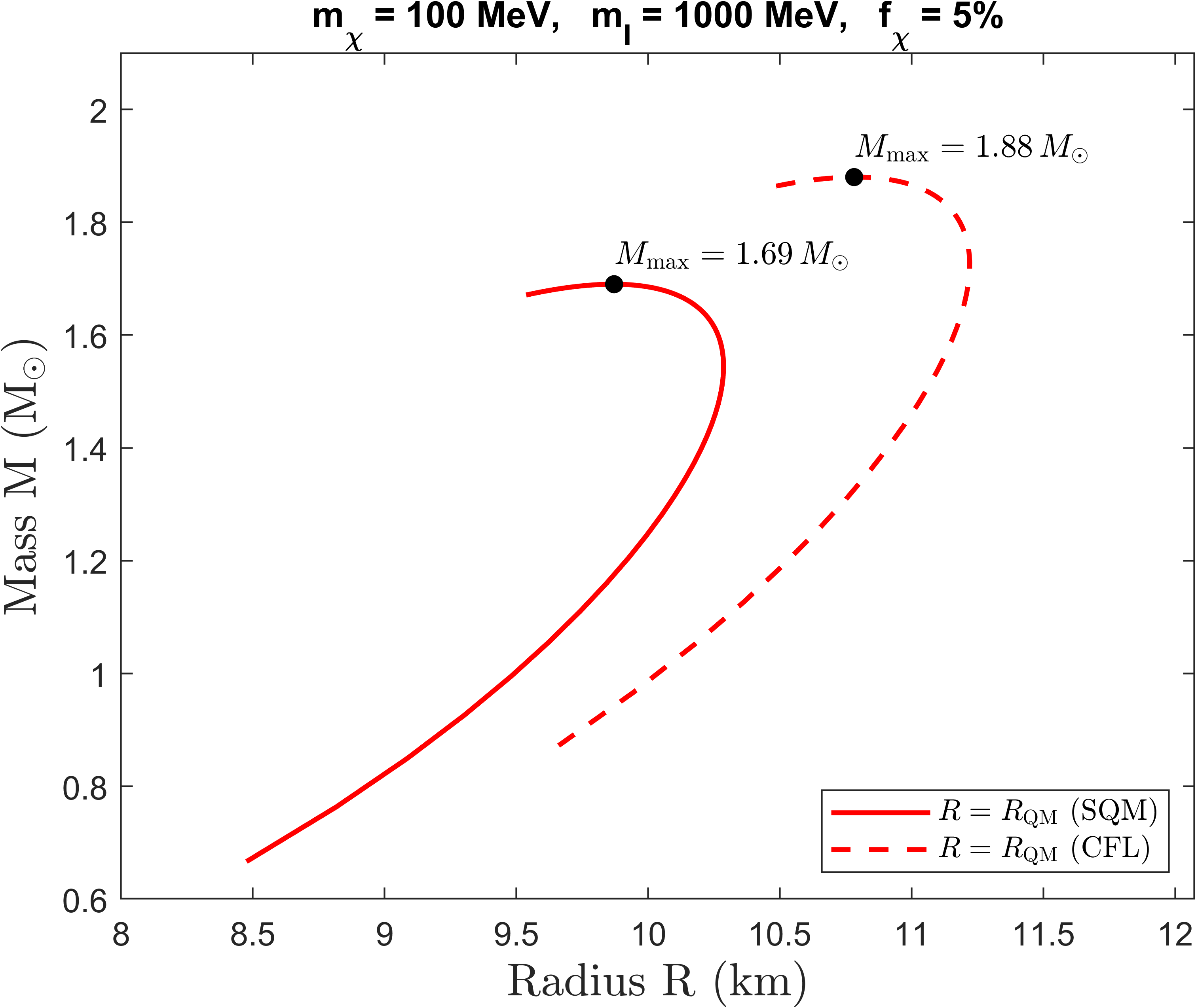}
        \caption{}
        \label{fig:MR12}
    \end{subfigure}

    \vspace{0.5em}

    % Row 2
    \begin{subfigure}{0.31\textwidth}
        \includegraphics[width=\linewidth]{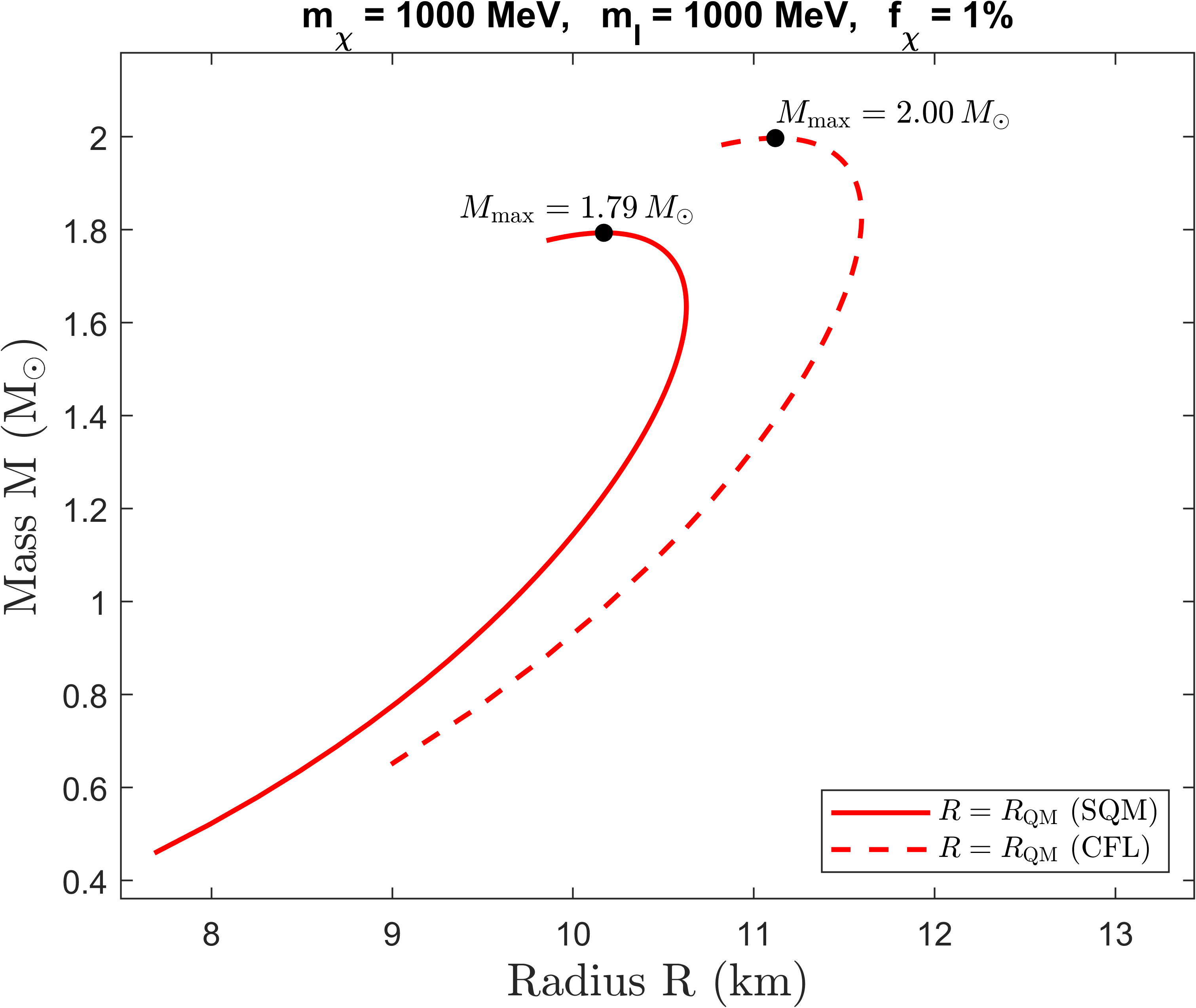}
        \caption{}
        \label{fig:MR13}
    \end{subfigure}
    \hfill
    \begin{subfigure}{0.31\textwidth}
        \includegraphics[width=\linewidth]{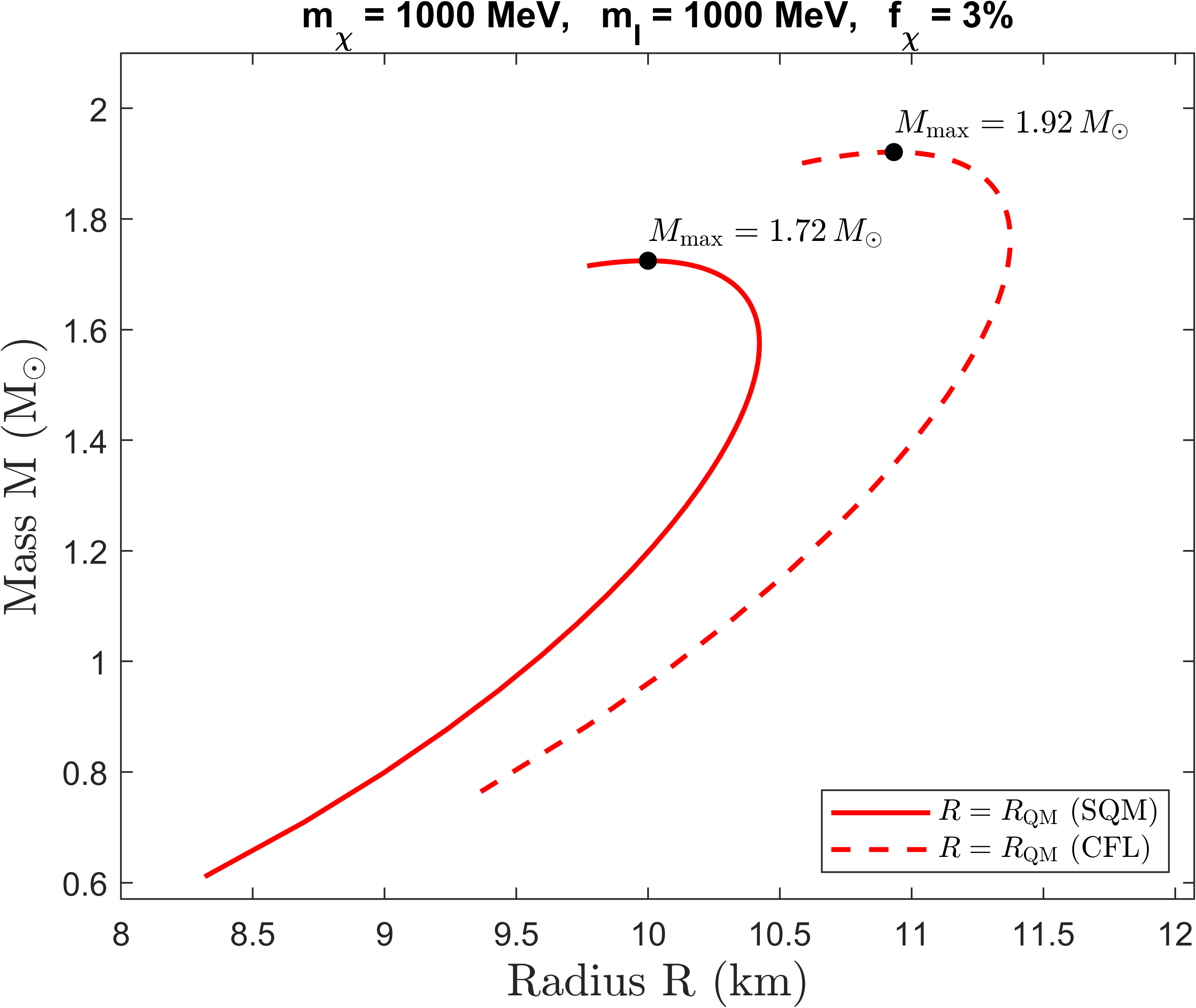}
        \caption{}
        \label{fig:MR14}
    \end{subfigure}
    \hfill
    \begin{subfigure}{0.31\textwidth}
        \includegraphics[width=\linewidth]{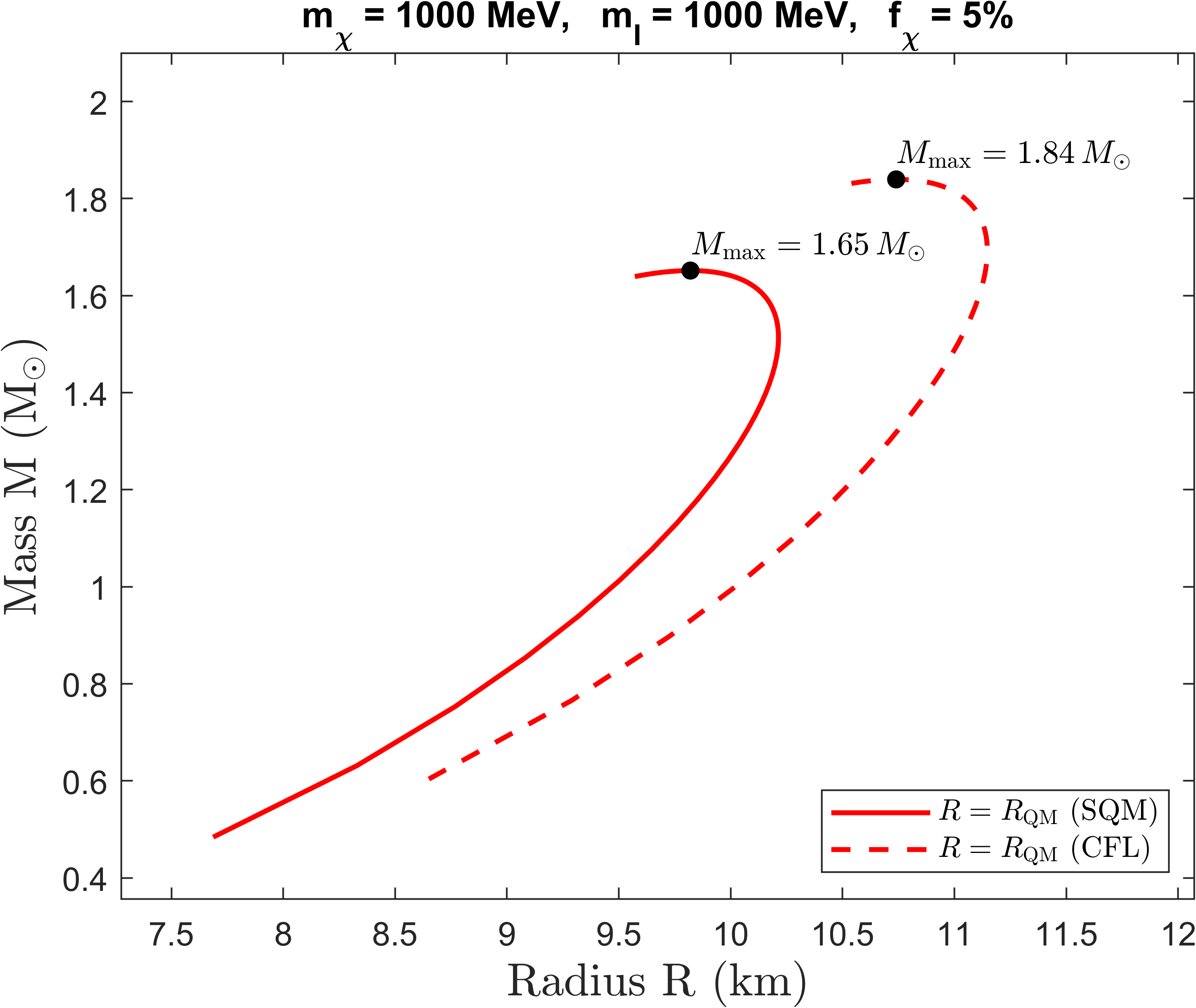}
        \caption{}
        \label{fig:MR15}
    \end{subfigure}

    \caption{Mass-radius relations of dark-matter-admixed quark stars for
    $m_I=1000$ MeV, considering the indicated values of $m_\chi$ and
    $f_\chi$.}
    \label{fig:MR_1000}
\end{figure*}

Figure~\ref{fig:MR_250} and ~\ref{fig:MR_1000} shows the mass-radius relations for different DM particle masses and mass fractions for both the strongly interacting $(m_I=250 MeV)$ and the weakly interacting $(m_I=1000 MeV)$ scenarios of SQM and CFL phases of the Quark Star. In general, the maximum mass decreases with increasing DM fraction. This is because the added DM contributes to the gravitational mass of the star without providing sufficient pressure support to compensate for the additional gravitational attraction. Consequently, a larger DM fraction results in a lower maximum mass.

For $m_\chi=100$ MeV and $m_I=250$ MeV, the configurations with $f_\chi=3\%$ and $5\%$ develop an extended DM halo over a range of central energy densities. In these cases, the mass-radius sequences terminate before reaching the $dM/d\epsilon_{c,\mathrm{QM}}=0$ point. This occurs because the DM chemical potential has an upper limit, whereas the QM chemical potential does not. Beyond this limit, no equilibrium configuration satisfying the prescribed DM fraction can be obtained.

The maximum mass also decreases with increasing $m_\chi$ and $m_I$ for the parameter range considered. This behavior is associated with the softening of the DM EoS, which reduces the pressure support provided by the DM component and consequently lowers the maximum mass of the two-fluid configuration.

\subsection{Tidal Deformability}
\begin{figure*}[t]
    \centering

    % Row 1
    \begin{subfigure}{0.30\textwidth}
        \includegraphics[width=\linewidth]{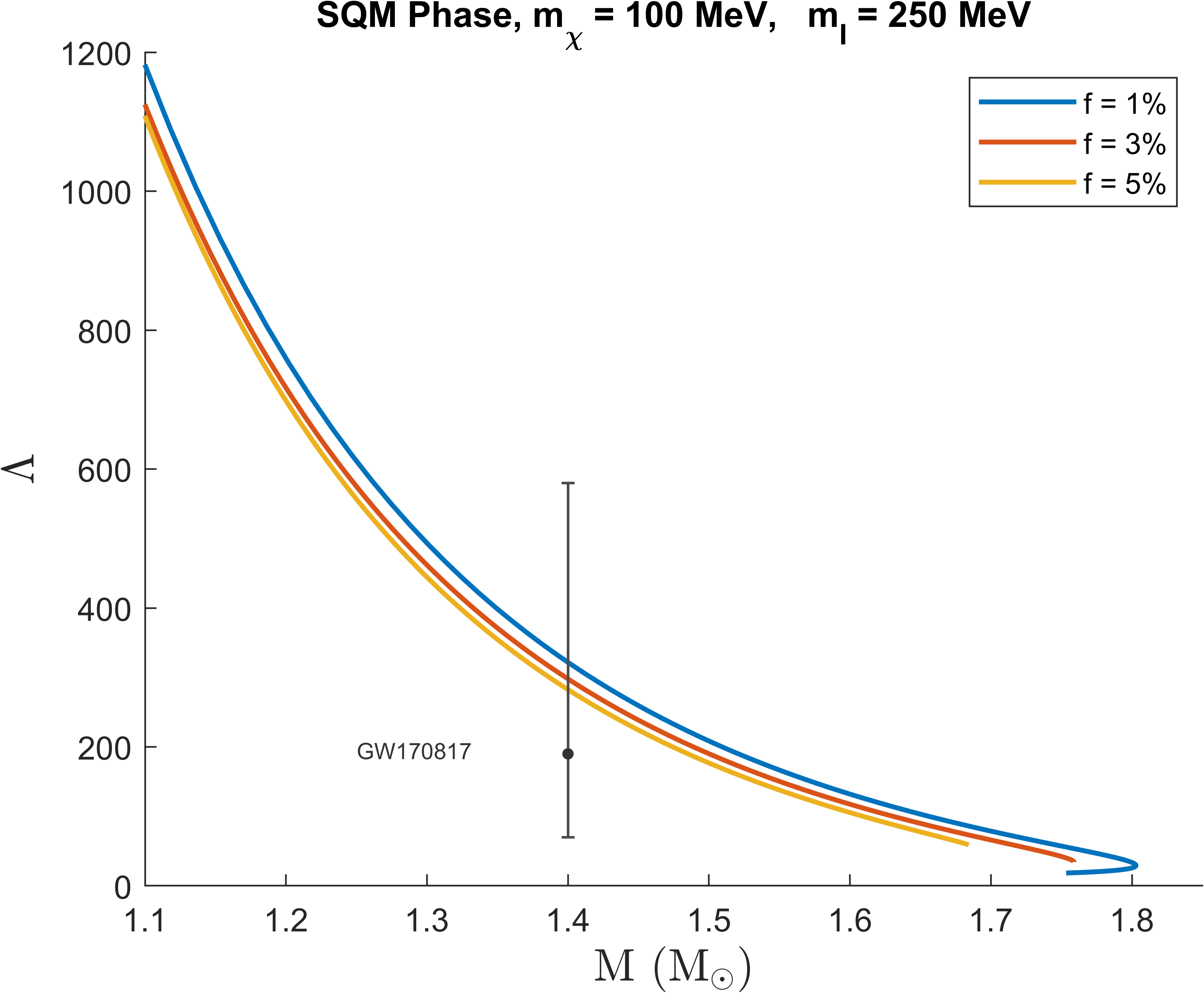}
        \caption{}
    \end{subfigure}
    \hfill
    \begin{subfigure}{0.30\textwidth}
        \includegraphics[width=\linewidth]{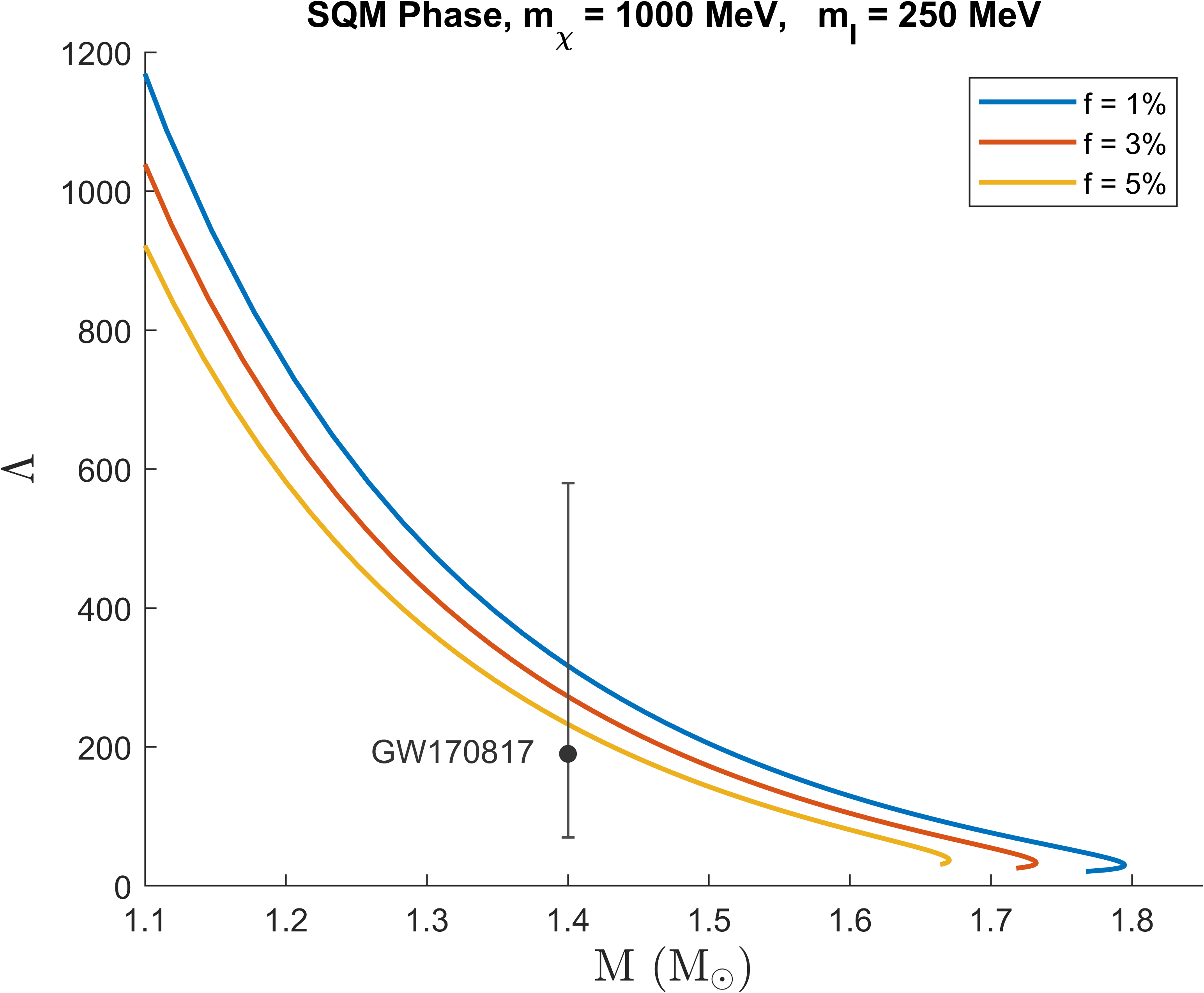}
        \caption{}
    \end{subfigure}

    \vspace{0.15em}

    % Row 2
    \begin{subfigure}{0.30\textwidth}
        \includegraphics[width=\linewidth]{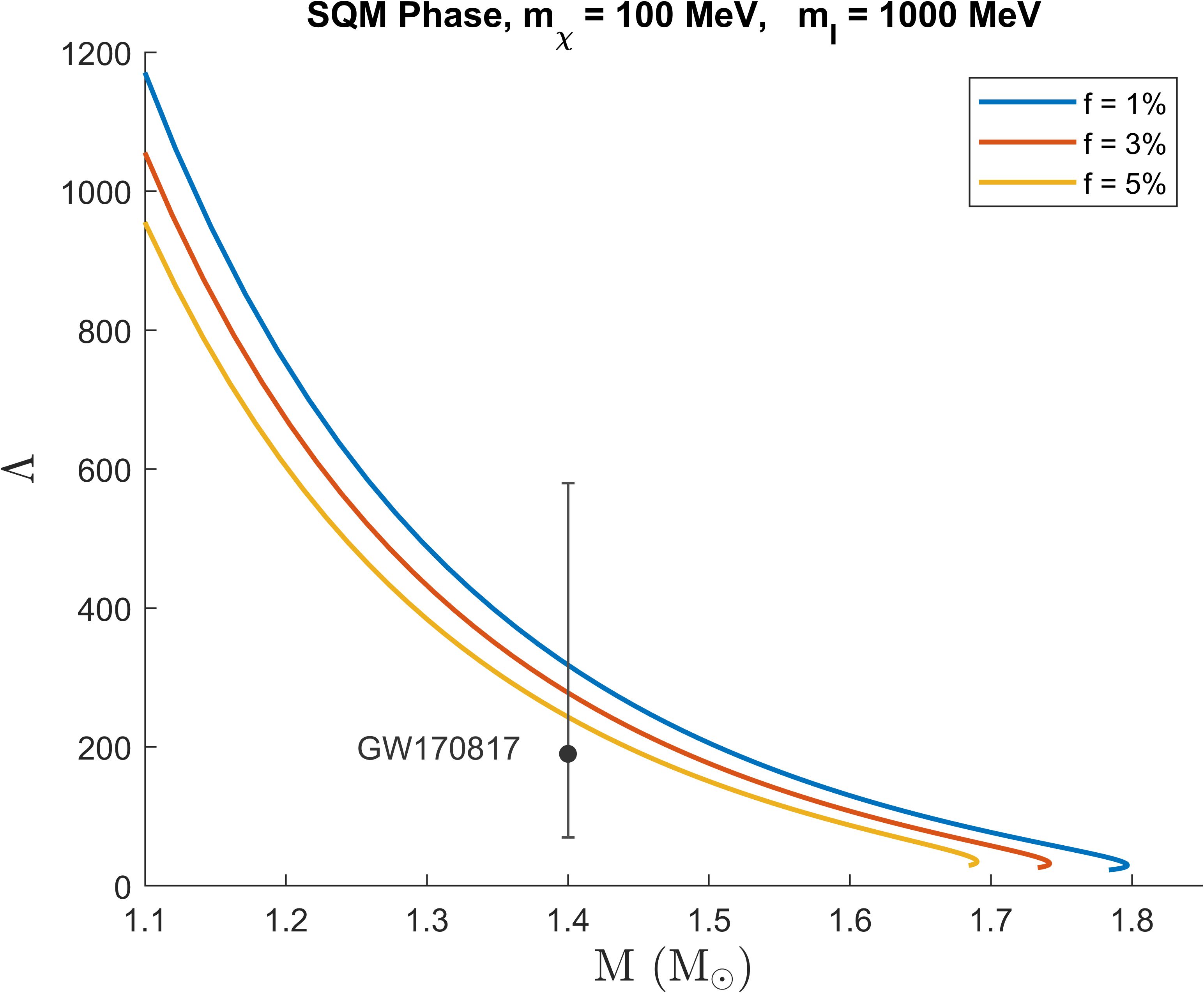}
        \caption{}
    \end{subfigure}
    \hfill
    \begin{subfigure}{0.30\textwidth}
        \includegraphics[width=\linewidth]{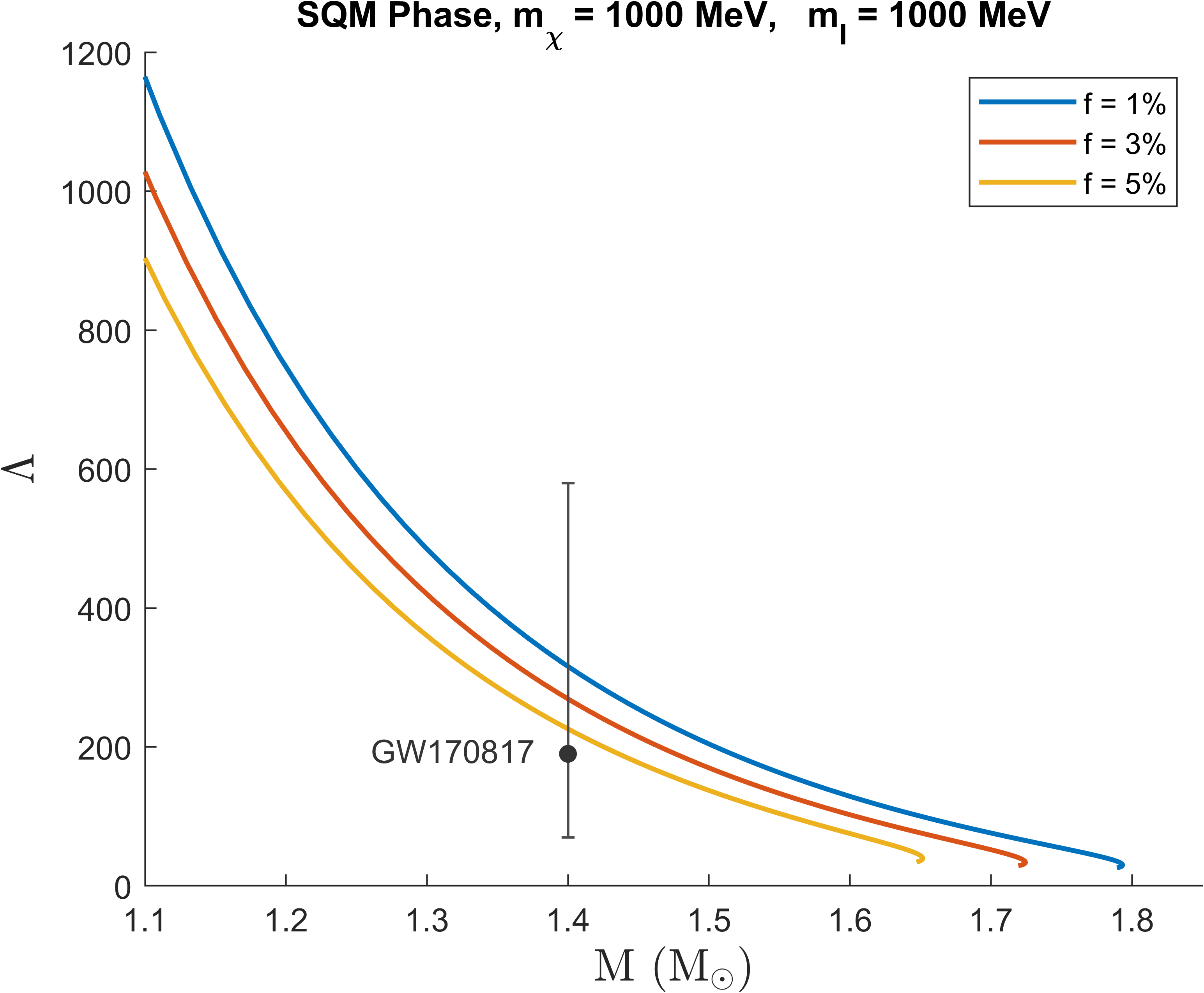}
        \caption{}
    \end{subfigure}

    \vspace{0.15em}

    % Row 3
    \begin{subfigure}{0.30\textwidth}
        \includegraphics[width=\linewidth]{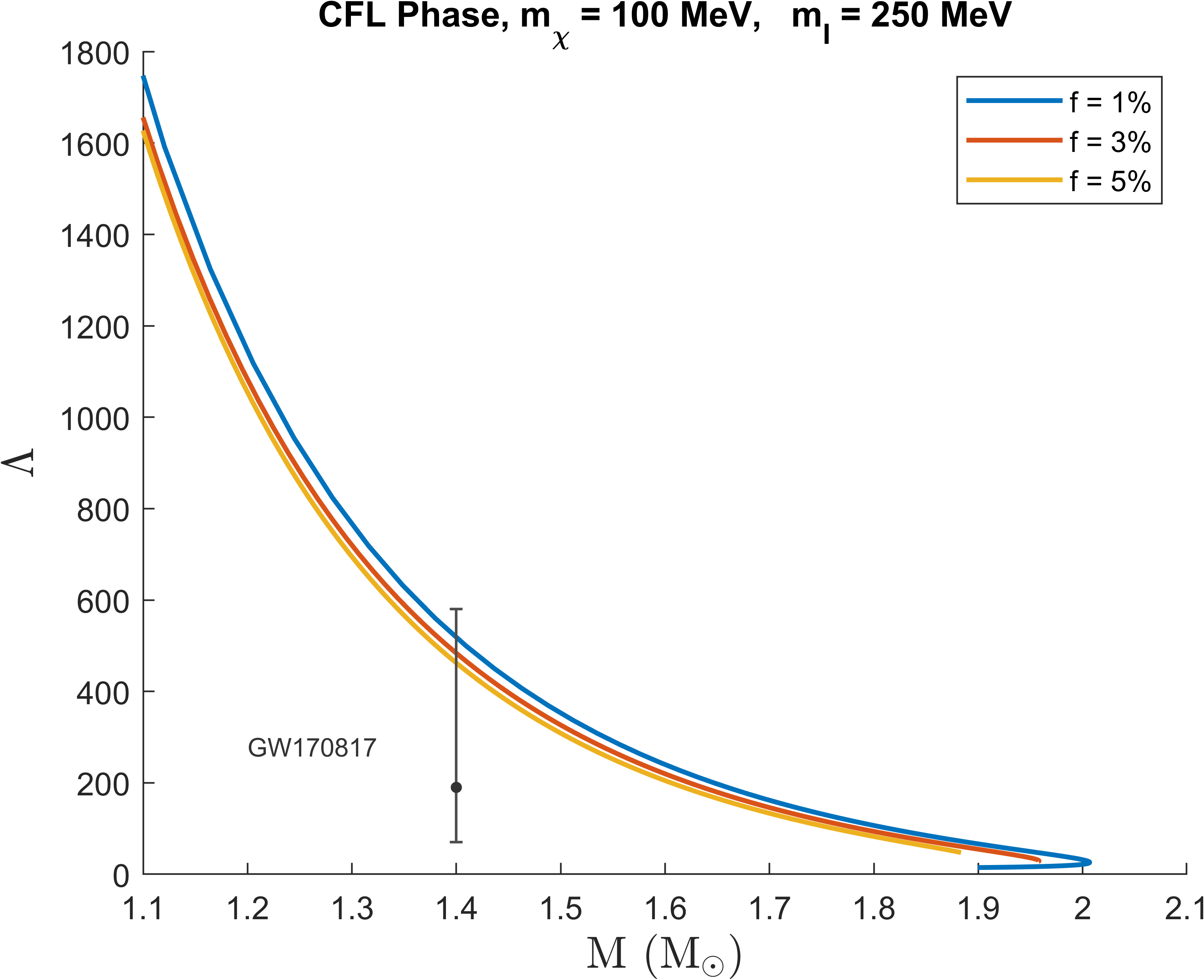}
        \caption{}
    \end{subfigure}
    \hfill
    \begin{subfigure}{0.30\textwidth}
        \includegraphics[width=\linewidth]{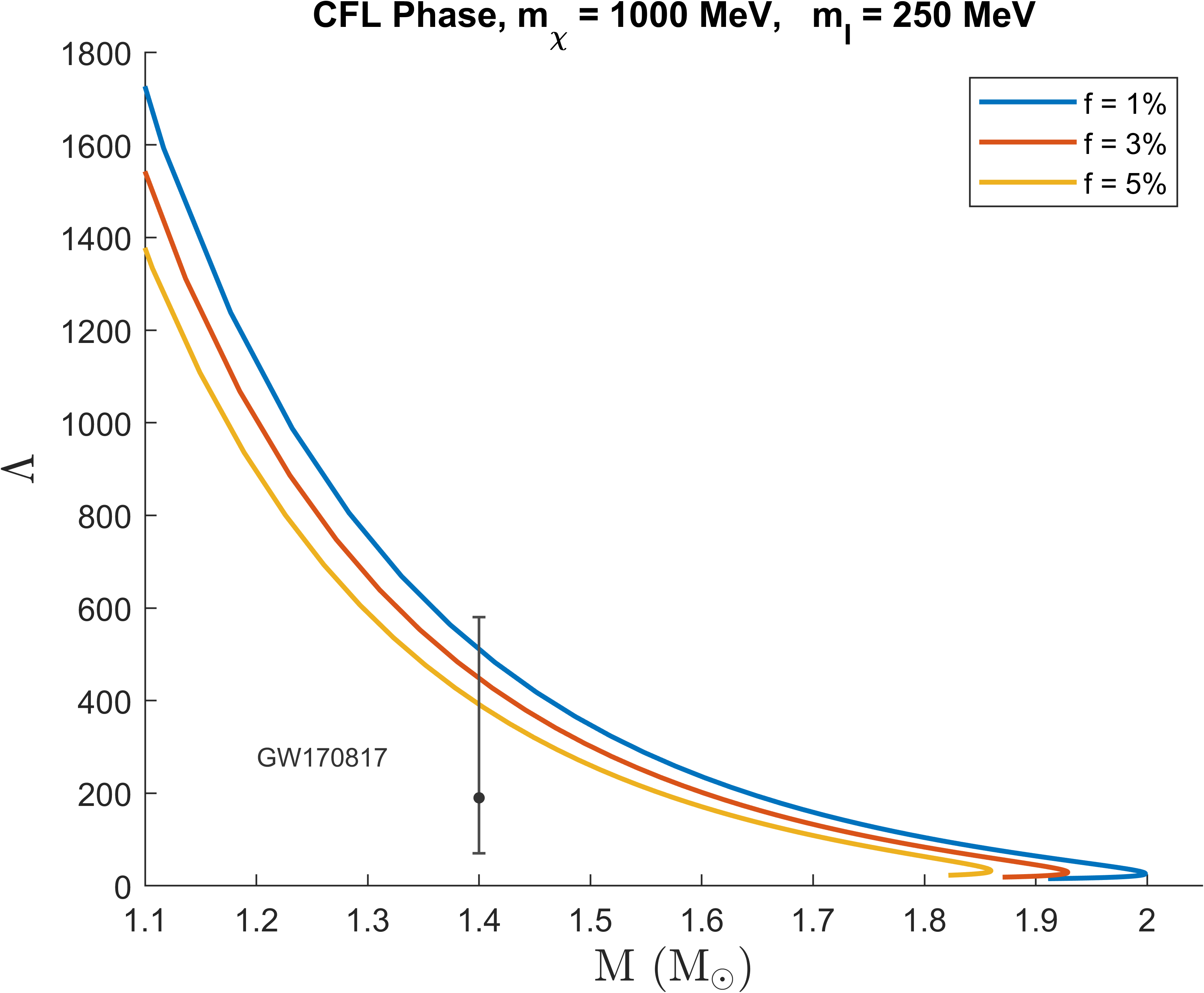}
        \caption{}
    \end{subfigure}

    \vspace{0.15em}

    % Row 4
    \begin{subfigure}{0.30\textwidth}
        \includegraphics[width=\linewidth]{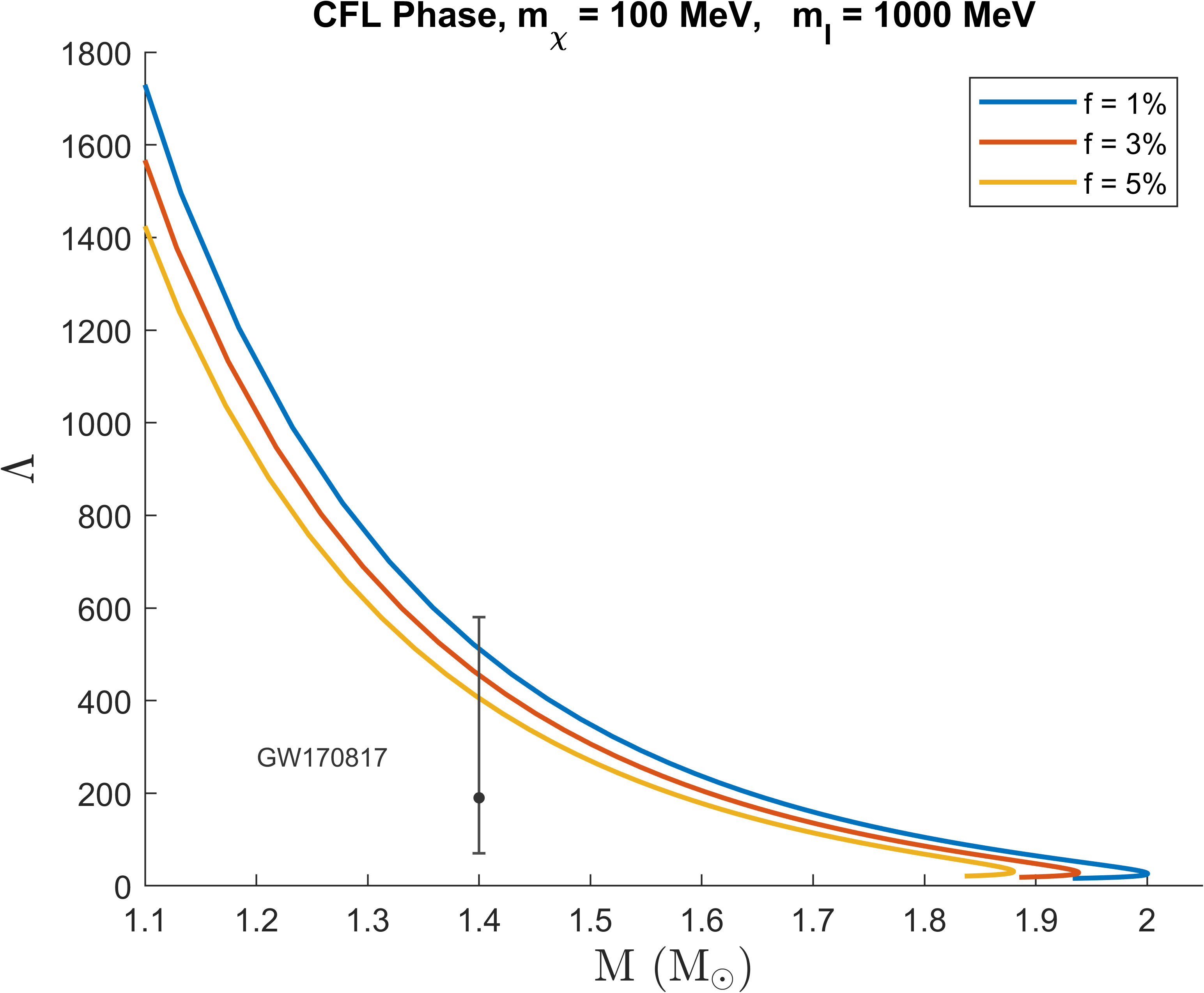}
        \caption{}
    \end{subfigure}
    \hfill
    \begin{subfigure}{0.30\textwidth}
        \includegraphics[width=\linewidth]{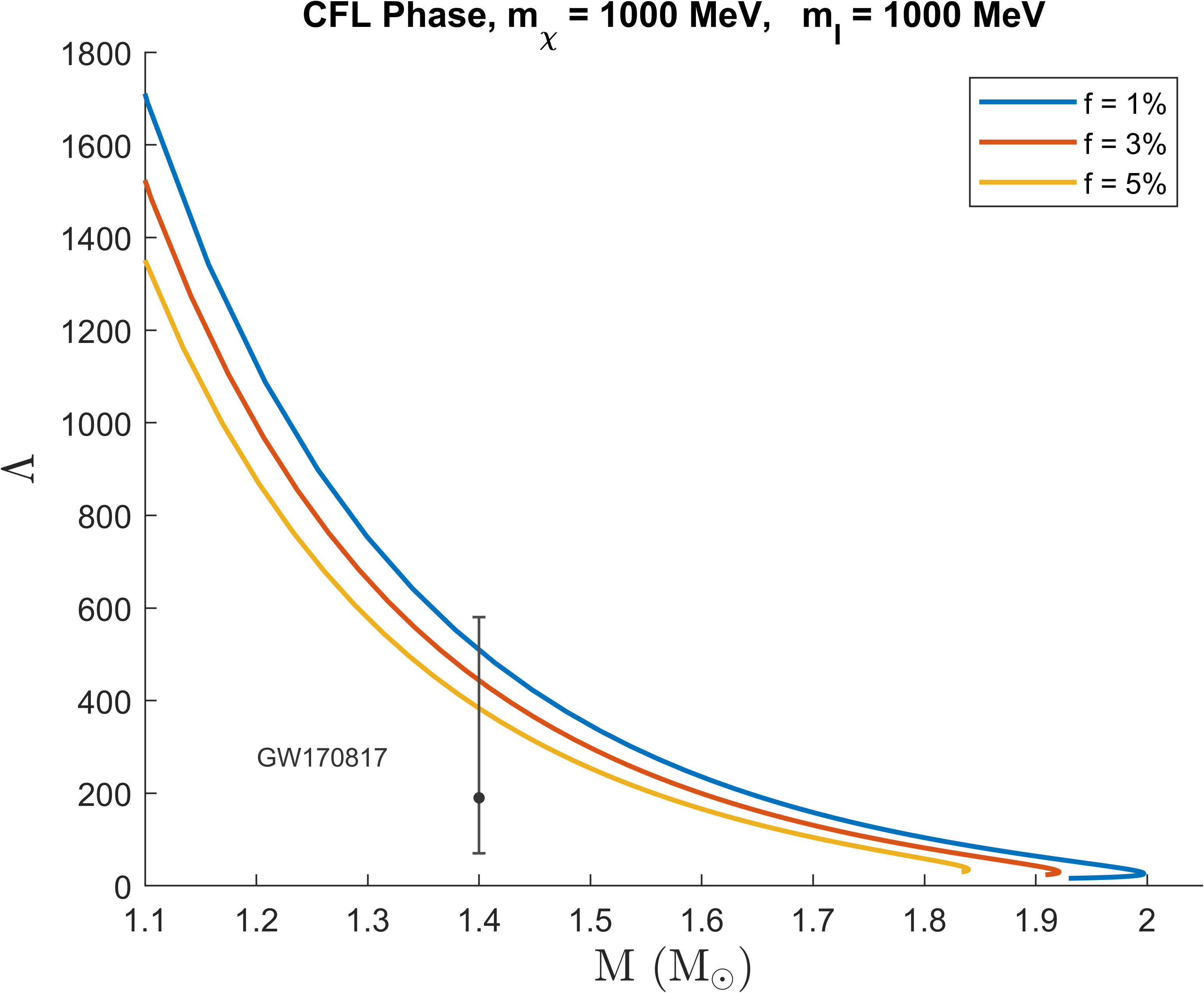}
        \caption{}
    \end{subfigure}

    \caption{Tidal deformability of dark-matter-admixed quark stars for the different combinations of $m_\chi$, $m_I$, and $f_\chi$.}
    \label{fig:tidal_deformability}
\end{figure*}

Figure~\ref{fig:tidal_deformability} shows the dimensionless tidal deformability for the different combinations of dark matter particle mass, self-interaction strength, and dark matter fraction. The tidal deformability decreases with increasing dark matter fraction, indicating an increase in the compactness of the dark-matter-admixed star. A decrease in $\Lambda$ is also observed with increasing dark matter particle mass $m_\chi$ and self-interaction strength $m_I$ over the parameter range considered.

All parameter combinations, except those shown in panels (f) and (l), are consistent with the tidal deformability constraint inferred from GW170817 \cite{abbott2017gw170817}.For the parameter combinations corresponding to panels (f) and (l), the
maximum mass of the stellar sequence is below $1.4\,M_\odot$.
Consequently, these sequences do not contain a $1.4\,M_\odot$ configuration,
and the GW170817 constraint on $\Lambda_{1.4}$ is therefore not applicable
to them. This does not by itself rule out these parameter combinations,
but indicates that they cannot be constrained using the $\Lambda_{1.4}$
bound from GW170817.

\clearpage

\begin{widetext}
\begin{center}
\captionof{table}{Tidal deformability at $M=1.4\,M_\odot$ for different
dark matter parameters in the SQM and CFL phases.}
\label{tab:lambda_14}
\begingroup
\renewcommand{\arraystretch}{1.1}
\begin{ruledtabular}
\begin{tabular}{ccccc}
$m_\chi$ (MeV) & $m_I$ (MeV) & $f_\chi$ (\%) &
$\Lambda_{1.4}^{\mathrm{SQM}}$ &
$\Lambda_{1.4}^{\mathrm{CFL}}$ \\
\hline
\multirow{6}{*}{100}
 & \multirow{3}{*}{250}
 & 1 & 321.76  & 518.65 \\
 & & 3 & 297.89 & 483.63 \\
 & & 5 & 282.52 & 462.34 \\
\cline{2-5}
 & \multirow{3}{*}{1000}
 & 1 & 317.96 & 511.98 \\
 & & 3 & 277.97 & 455.30 \\
 & & 5 & 243.04 & 405.48 \\
\hline
\multirow{6}{*}{1000}
 & \multirow{3}{*}{250}
 & 1 & 316.77 & 511.26 \\
 & & 3 & 272.56 & 448.48 \\
 & & 5 & 232.64 & 391.73 \\
\cline{2-5}
 & \multirow{3}{*}{1000}
 & 1 & 315.88 & 509.97 \\
 & & 3 & 269.13 & 443.72 \\
 & & 5 & 225.89 & 383.36 \\
\end{tabular}
\end{ruledtabular}
\endgroup
\end{center}
\makeatletter
\global\setbox\widetext@bot=\hbox{}
\makeatother
\end{widetext}
\vspace{-8pt}
\enlargethispage{2\baselineskip}

\subsection{Radial Stability}
The usual criterion for static stability in one-fluid stars $\frac{\partial M}{\partial \epsilon_c}$ cannot be applied for two-fluid stars. Only the frequency analysis can provide information about the stability of the star. The solutions to the radial oscillation equations mentioned in section 6 , considering an oscillating QM core in the DM background, has been presented in Figures 5 and 6, which depict the squared zero-mode frequency profiles for both Strange Quark Matter (SQM) and Color-Flavor Locked (CFL) phases under varying DM particle masses ($m_\chi = 100\text{ MeV}$ and $1000\text{ MeV}$), interactant masses ($m_I = 250\text{ MeV}$ and $1000\text{ MeV}$), and DM mass fractions ($f_\chi = 1\%, 3\%, \text{and } 5\%$).
\par
The striking feature that we can observe from this result is that the point of instability ($M_0$) corresponding to $\omega^2 =0$ exactly matches the maximum mass configuration obtained from the M-R plots of Figures 2 and 3.  Configurations with $\omega^2 > 0$ represent dynamically stable stars, while those beyond the turn-over point ($\omega^2 \le 0$) fall into the unstable branch. 
 The CFL EoS consistently exhibits higher maximum mass limits ($M_0$) compared to the SQM phase. Increasing the DM fraction $f_\chi$ leads to a monotonic decrease in the maximum stable mass ($M_0$). For the 3\% and 5\% cases of $m_\chi=100 MeV$ in the strongly interacting scenarios (Figures 5 (b) and 5 (c) ), the point of instability does not exist due to the upper limit of the DM chemical potential. 
\par
 Increasing the candidate DM particle mass $m_\chi$ shifts the stability boundary, slightly reducing $M_0$. Furthermore, the cases corresponding to weaker interaction ($m_I = 1000\text{ MeV}$) moderately soften the effective EoS, yielding lower overall maximum mass values than the $m_I = 250\text{ MeV}$ case. These stability curves demonstrate that while DM admixing softens the EoS and lowers $M_0$, CFL DM-admixed quark stars with small DM fractions ($f_\chi \lesssim 3\%$) remain fully compatible with observational constraints for $2 M_\odot$ compact objects.

\section{Conclusion}
We proposed a model of DM existing in the form of BEC with repulsive interaction. The chemical potential of the DM existing as BEC is limited to the interval $ \mu_{\chi} =  [m_{\chi} , \sqrt{2} m_{\chi} ]$. In the weak and strong coupling limits, the interval shrinks to lower and upper bounds, making the coupling limits qualitatively similar.
\par
We have considered two phases of the Quark Star, namely the Strange Quark Matter(SQM) Phase and the Color Flavor Locked(CFL) Phase. A detailed study was performed to analyze the effect of DM particle mass in the 100-1000 MeV mass range and self-interaction scale of 250-1000 MeV range on the total gravitational masses, tidal deformabilities and radial stabilities of the Quark Stars.
\par
In section VII we have discussed, how the varying DM fractions can alter the total gravitational mass, tidal deformability and radial stability of the Quark Stars. We computed the stellar structure of the admixed system by solving the two fluid TOV equations. We noticed that upon varying the DM particle mass and the interaction parameter, the admixed system showed significant changes in their stellar masses and radii. The calculated tidal deformability parameter of the admixed system showed consistent behavior with the GW170817 constraint. The static stability criterion $\frac{\partial M}{\partial \epsilon_c} \le  0$ might produce misleading results when applied to two fluid stars. For performing the stability analysis, we utilized a framework where we disturb the core QM component and the DM component exists in the background. The results of the $\omega_0^2 Vs M$ plots showed a striking consistency with the Mass-Radius plots, indicating that configurations corresponding to $\omega_0^2 < 0$ are unstable.
\par
Thus, accumulated DM should be considered in compact-star observations.

\begin{figure*}[t]
    \centering

    % Row 1
    \begin{subfigure}{0.31\textwidth}
        \includegraphics[width=\linewidth]{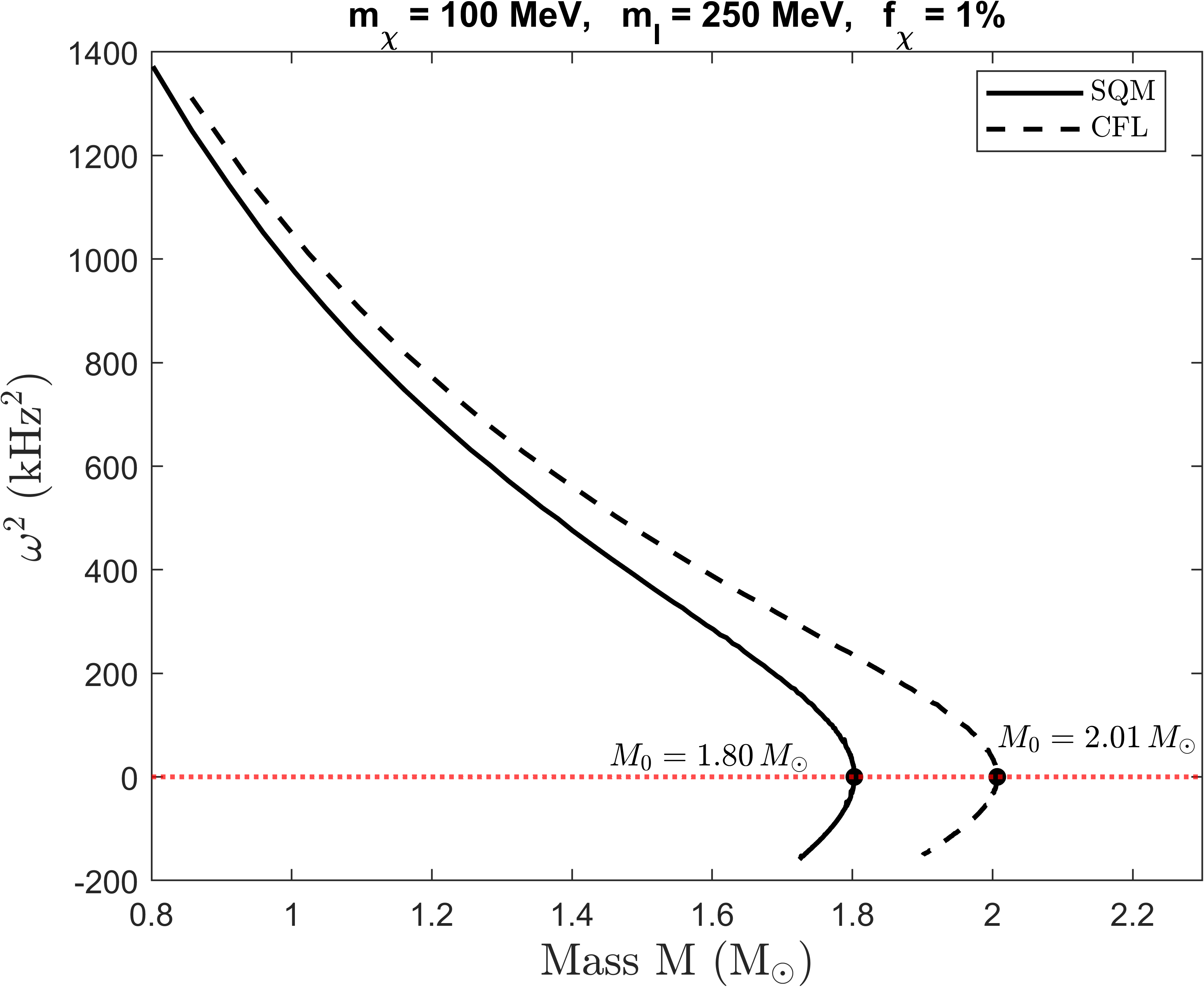}
        \caption{}
        \label{fig:S11}
    \end{subfigure}
    \hfill
    \begin{subfigure}{0.31\textwidth}
        \includegraphics[width=\linewidth]{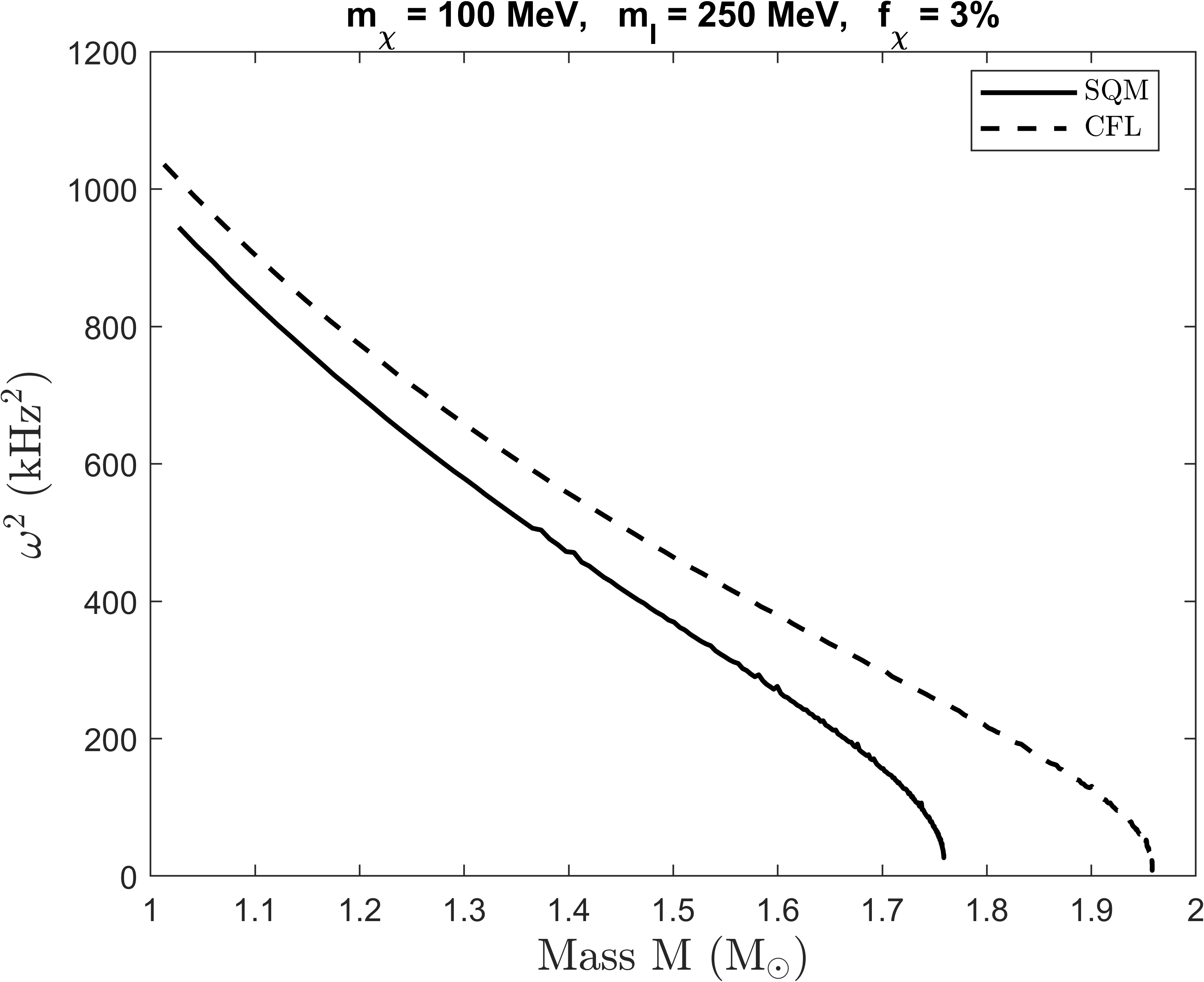}
        \caption{}
        \label{fig:S12}
    \end{subfigure}
    \hfill
    \begin{subfigure}{0.31\textwidth}
        \includegraphics[width=\linewidth]{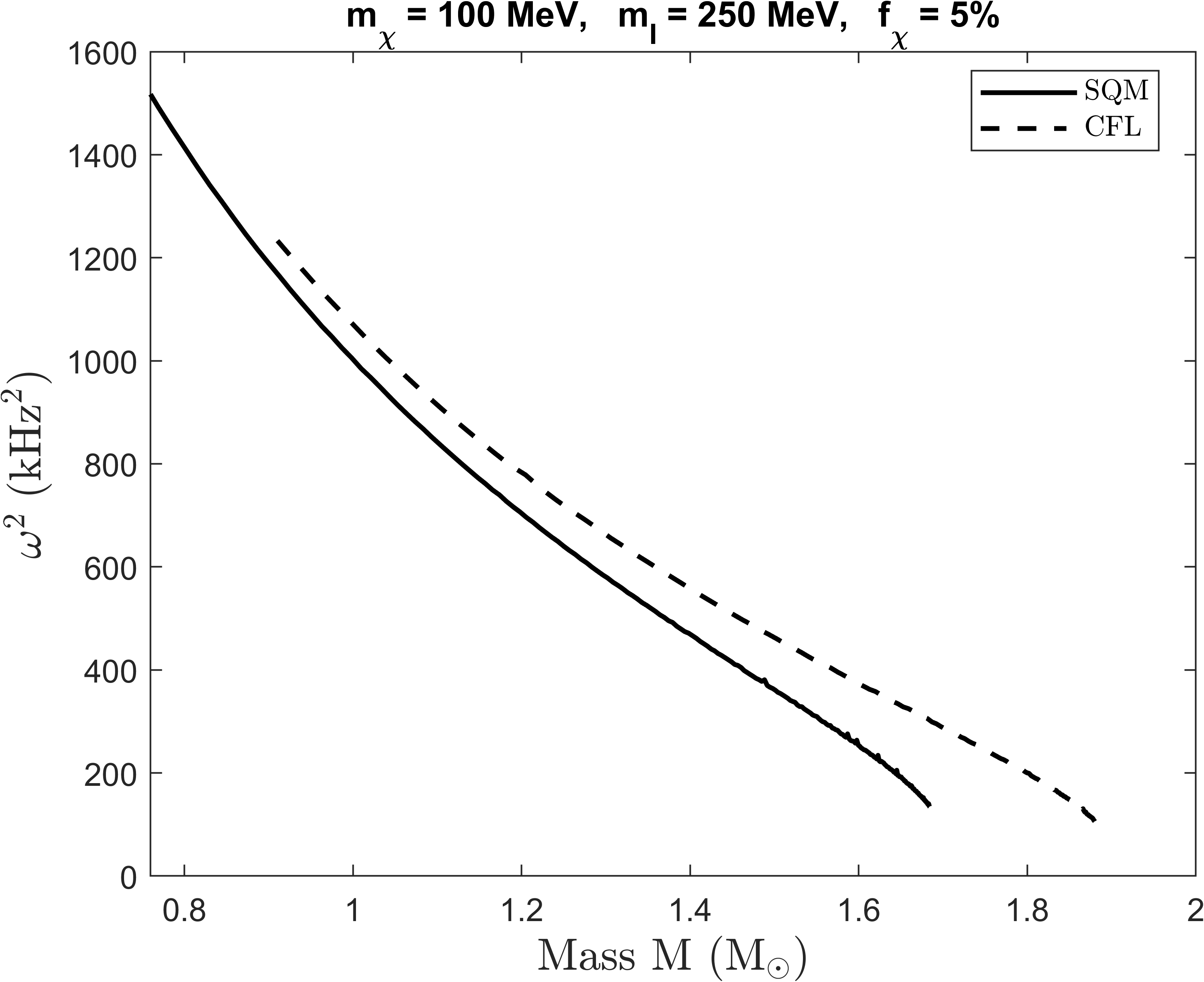}
        \caption{}
        \label{fig:S13}
    \end{subfigure}

    \vspace{0.5em}

    % Row 2
    \begin{subfigure}{0.31\textwidth}
        \includegraphics[width=\linewidth]{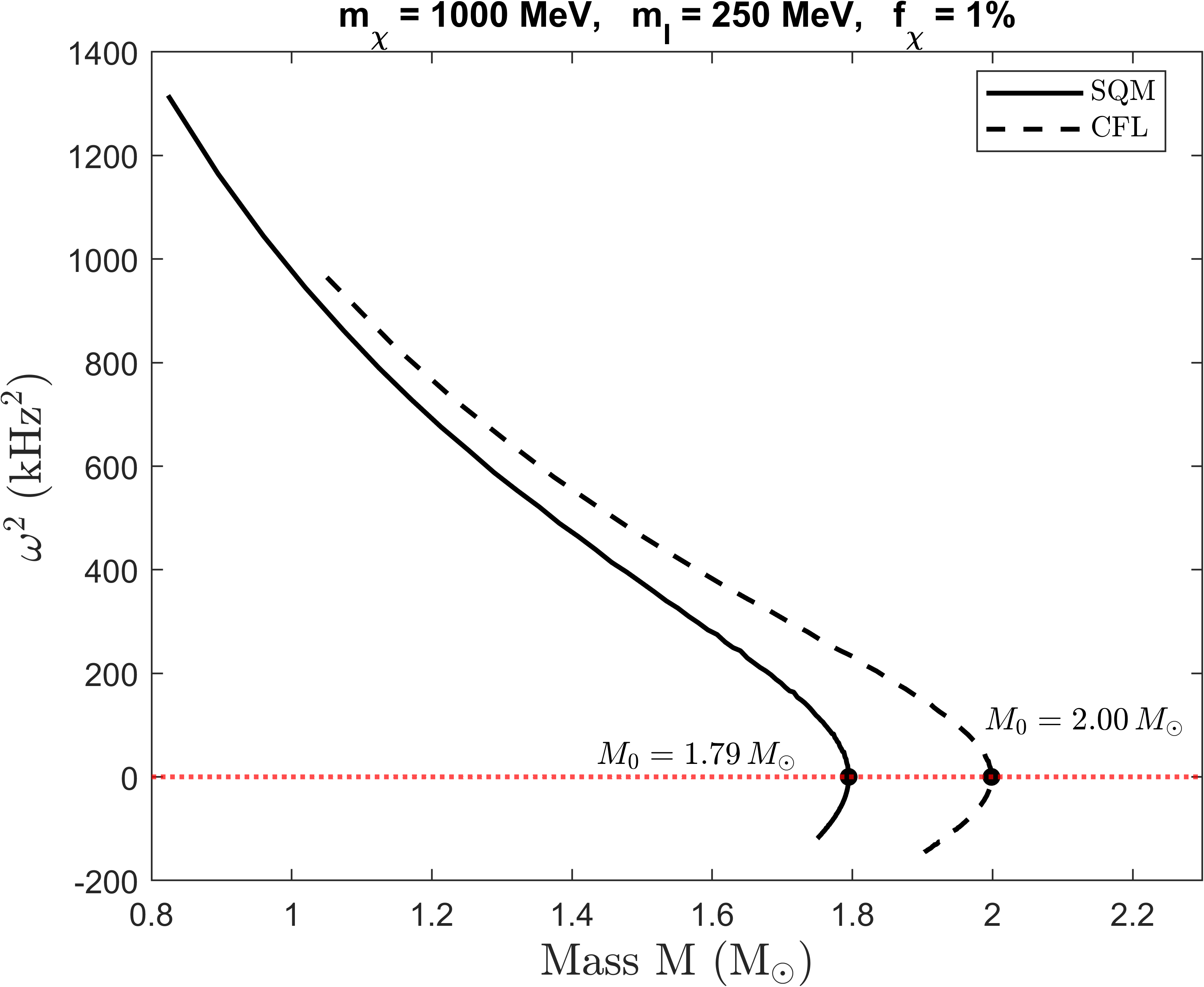}
        \caption{}
        \label{fig:S21}
    \end{subfigure}
    \hfill
    \begin{subfigure}{0.31\textwidth}
        \includegraphics[width=\linewidth]{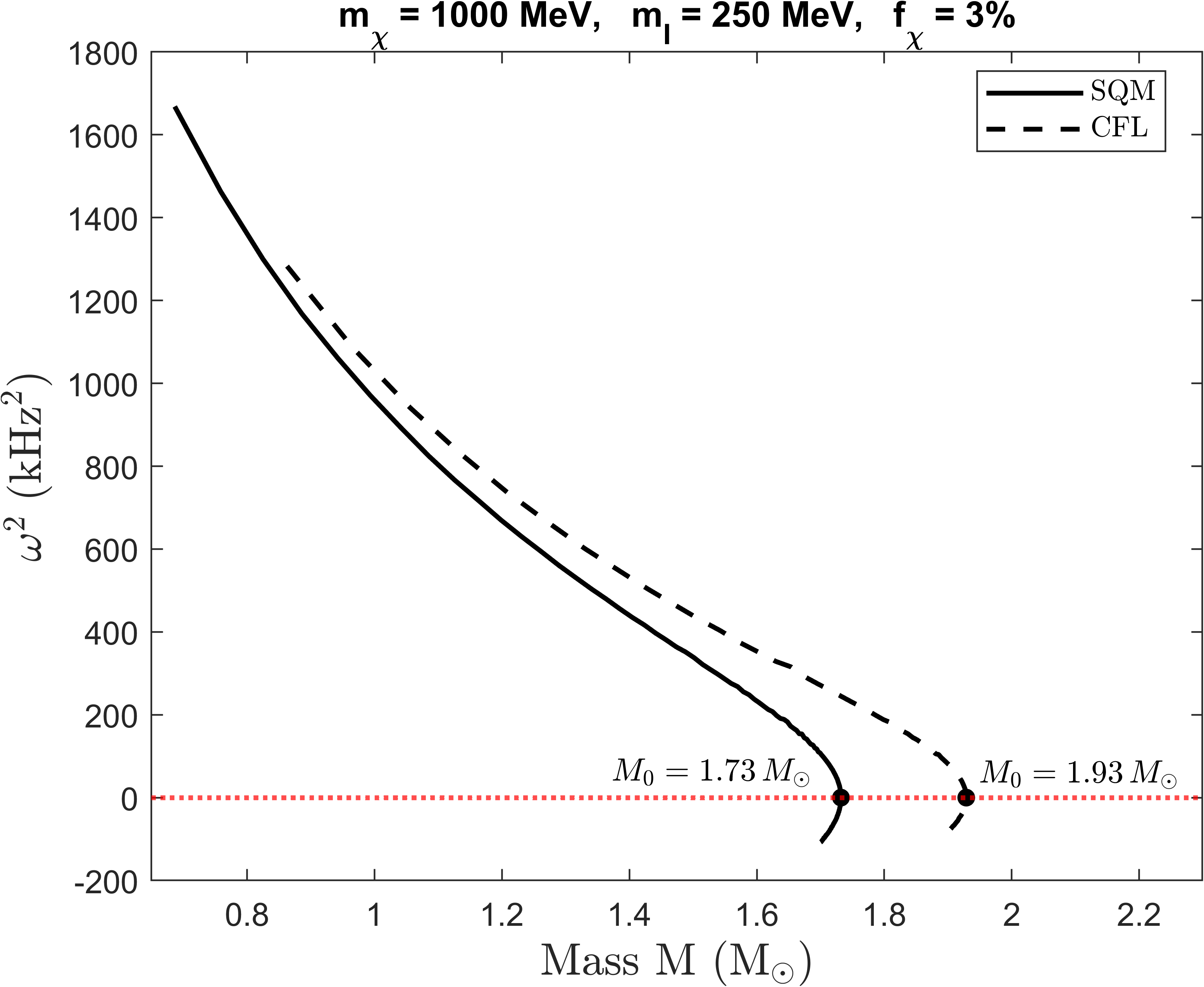}
        \caption{}
        \label{fig:S22}
    \end{subfigure}
    \hfill
    \begin{subfigure}{0.31\textwidth}
        \includegraphics[width=\linewidth]{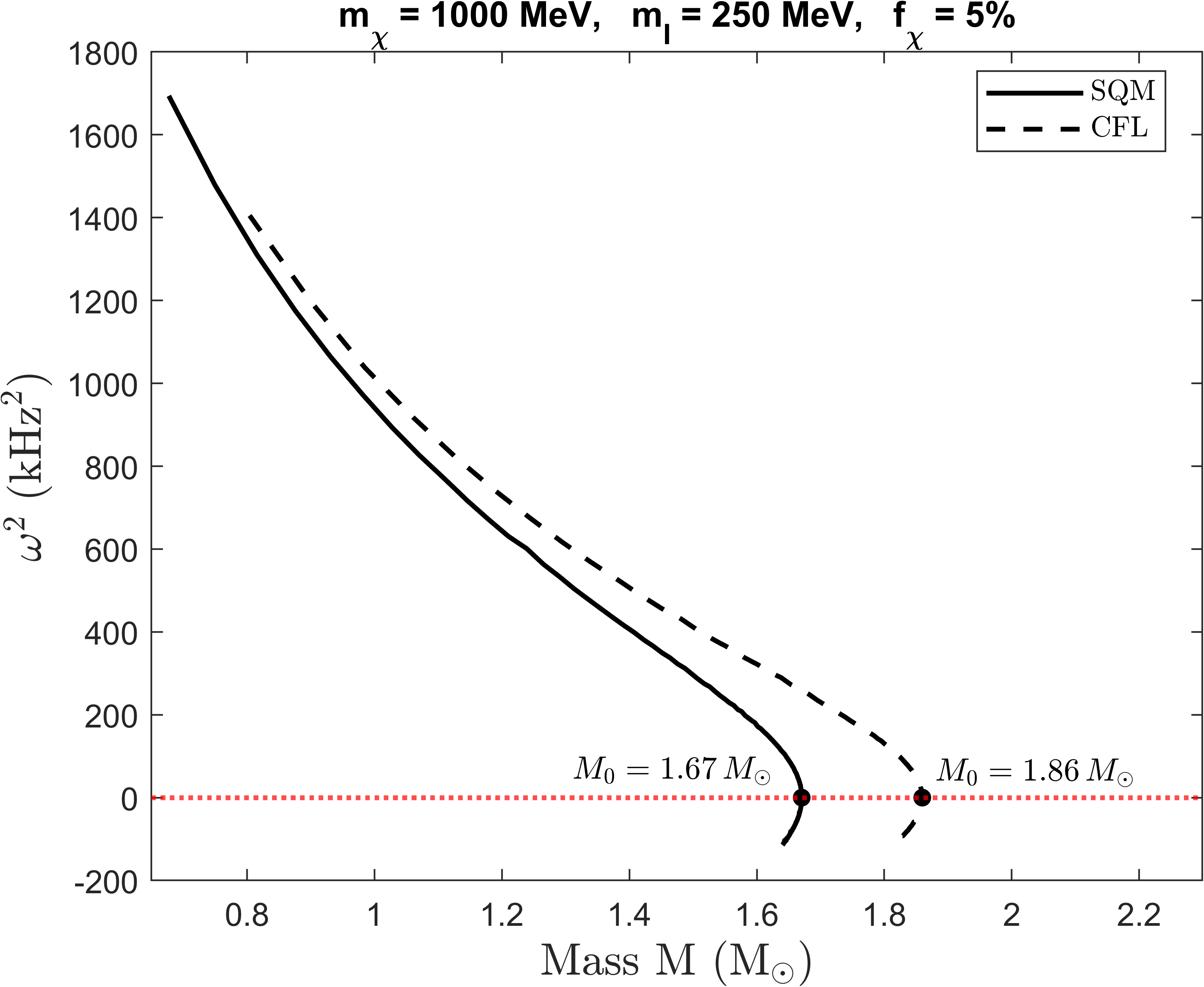}
        \caption{}
        \label{fig:S23}
    \end{subfigure}

    \caption{Squared zero-mode frequency as a function of gravitational
    mass for dark-matter-admixed quark stars with $m_I=250$ MeV, for the
    indicated values of $m_\chi$ and $f_\chi$.}
    \label{fig:Stability_250}
\end{figure*}

\begin{figure*}[t]
    \centering

    % Row 1
    \begin{subfigure}{0.31\textwidth}
        \includegraphics[width=\linewidth]{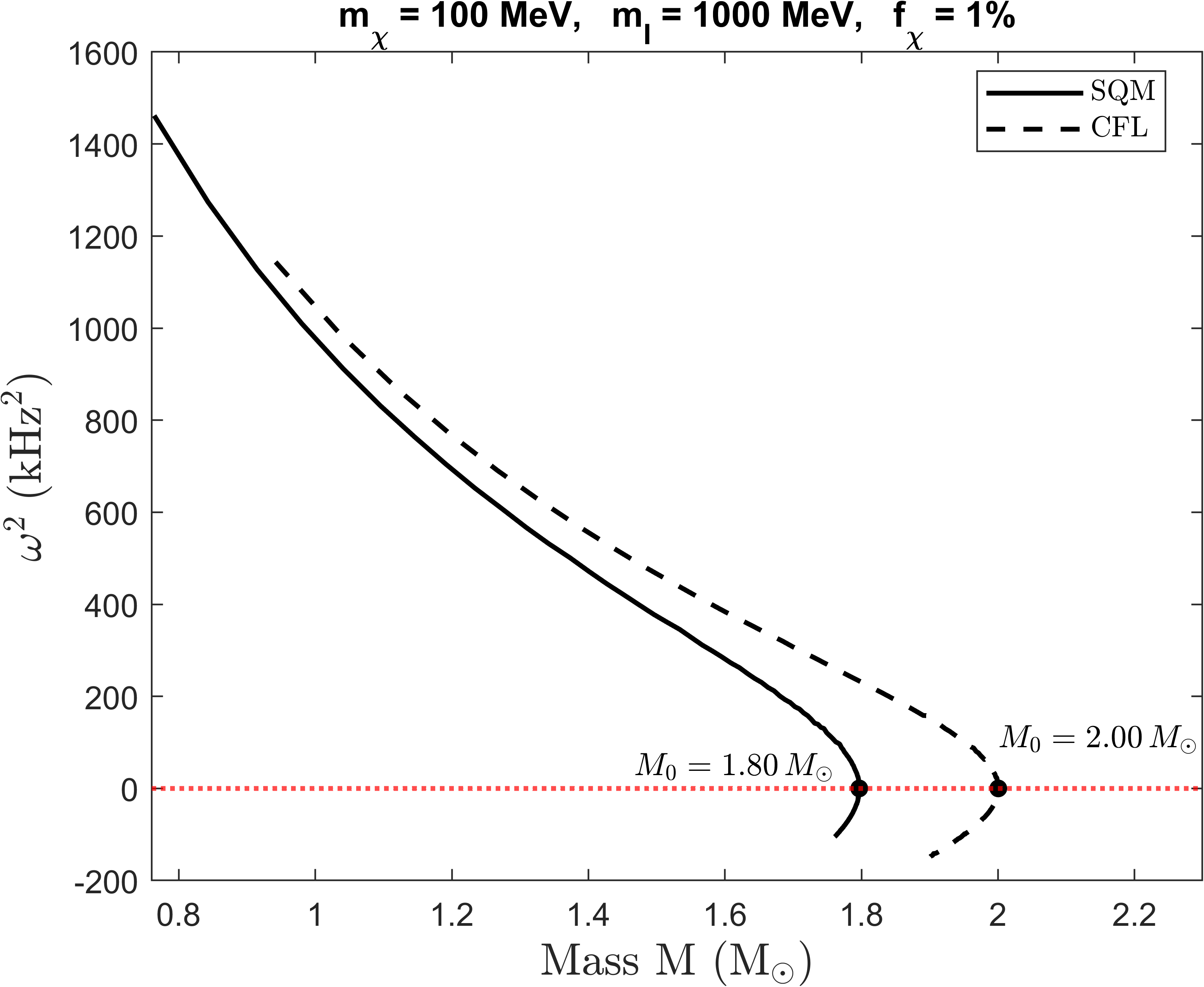}
        \caption{}
        \label{fig:S11_2}
    \end{subfigure}
    \hfill
    \begin{subfigure}{0.31\textwidth}
        \includegraphics[width=\linewidth]{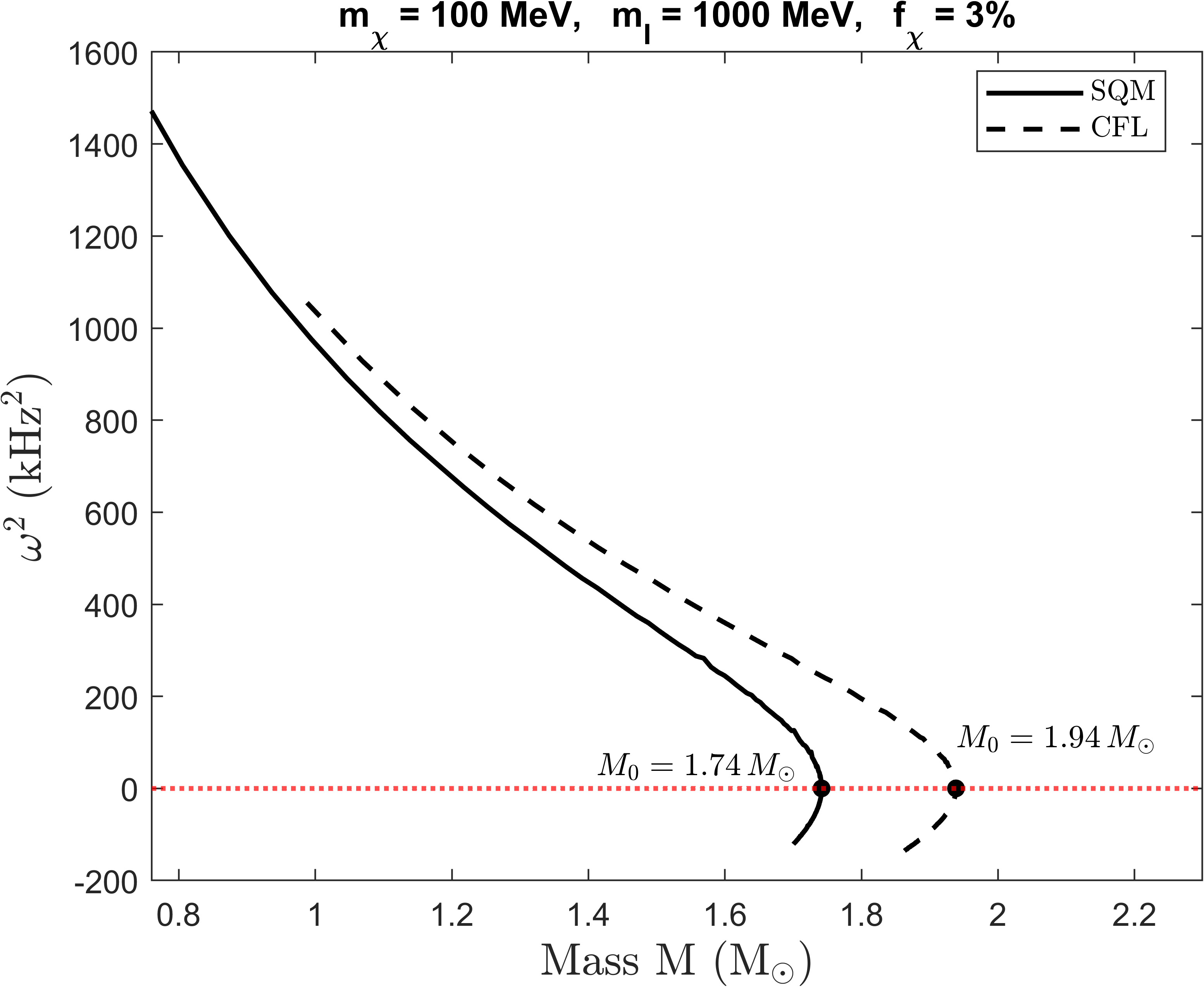}
        \caption{}
        \label{fig:S12_2}
    \end{subfigure}
    \hfill
    \begin{subfigure}{0.31\textwidth}
        \includegraphics[width=\linewidth]{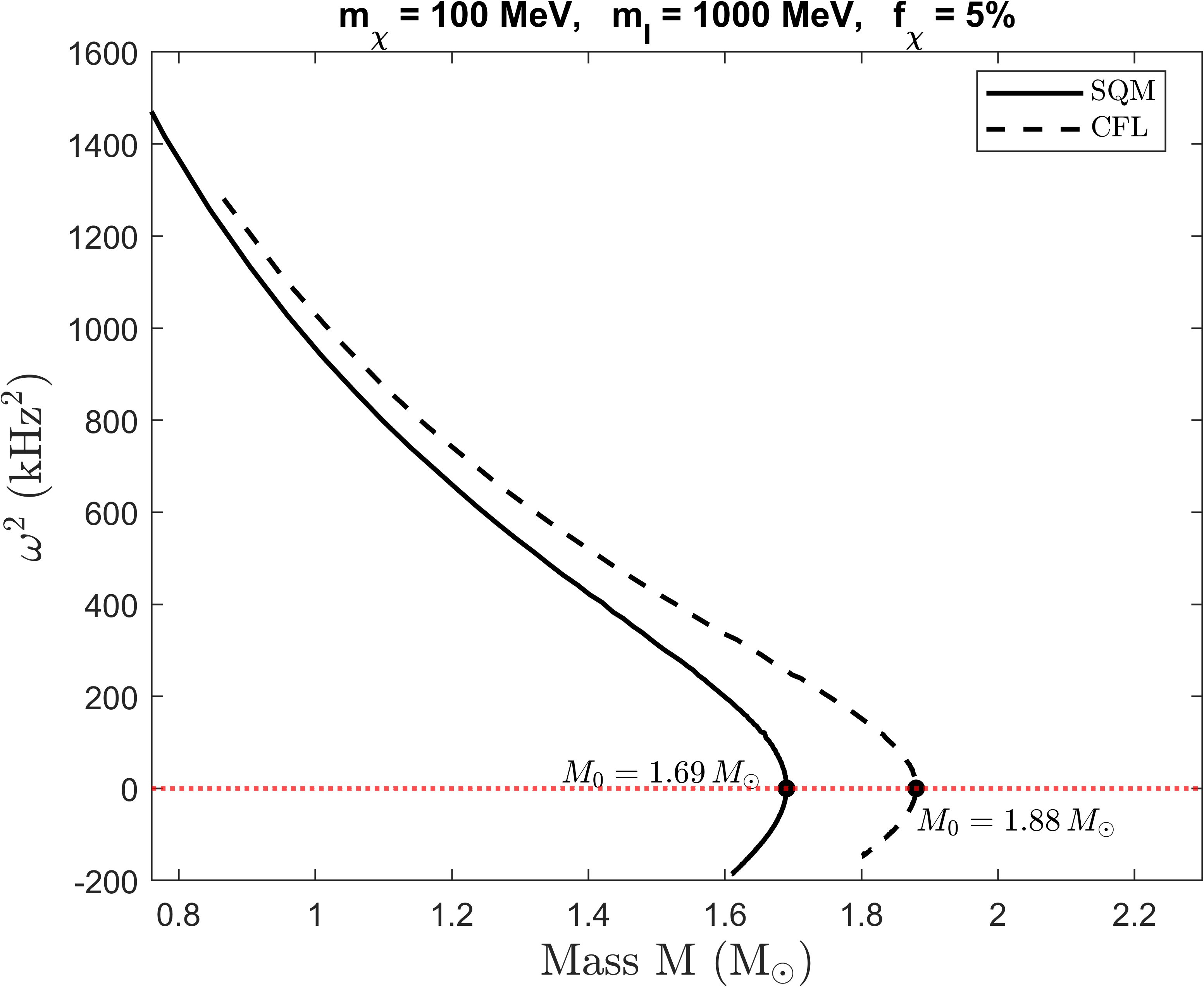}
        \caption{}
        \label{fig:S13_2}
    \end{subfigure}

    \vspace{0.5em}

    % Row 2
    \begin{subfigure}{0.31\textwidth}
        \includegraphics[width=\linewidth]{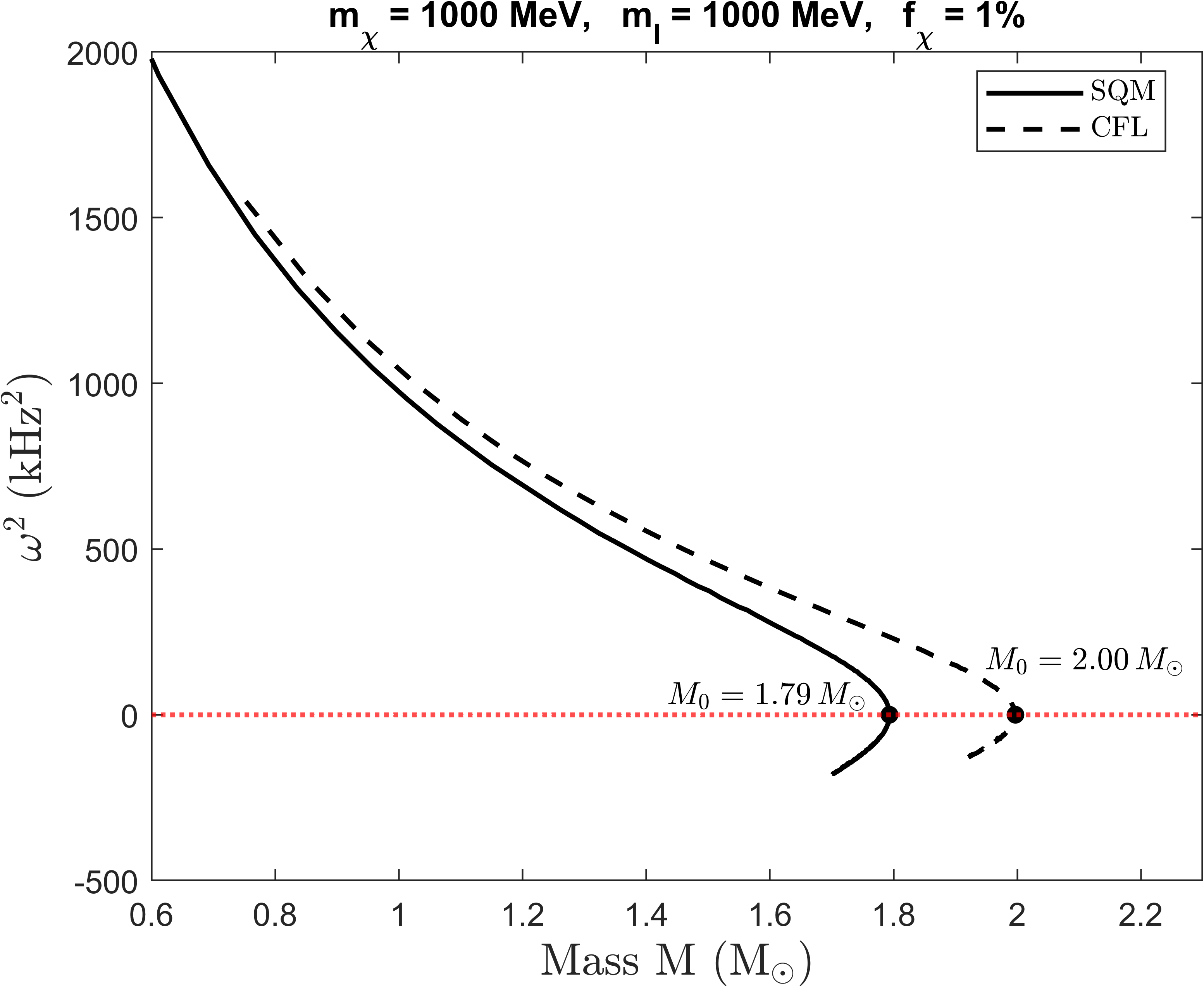}
        \caption{}
        \label{fig:S21_2}
    \end{subfigure}
    \hfill
    \begin{subfigure}{0.31\textwidth}
        \includegraphics[width=\linewidth]{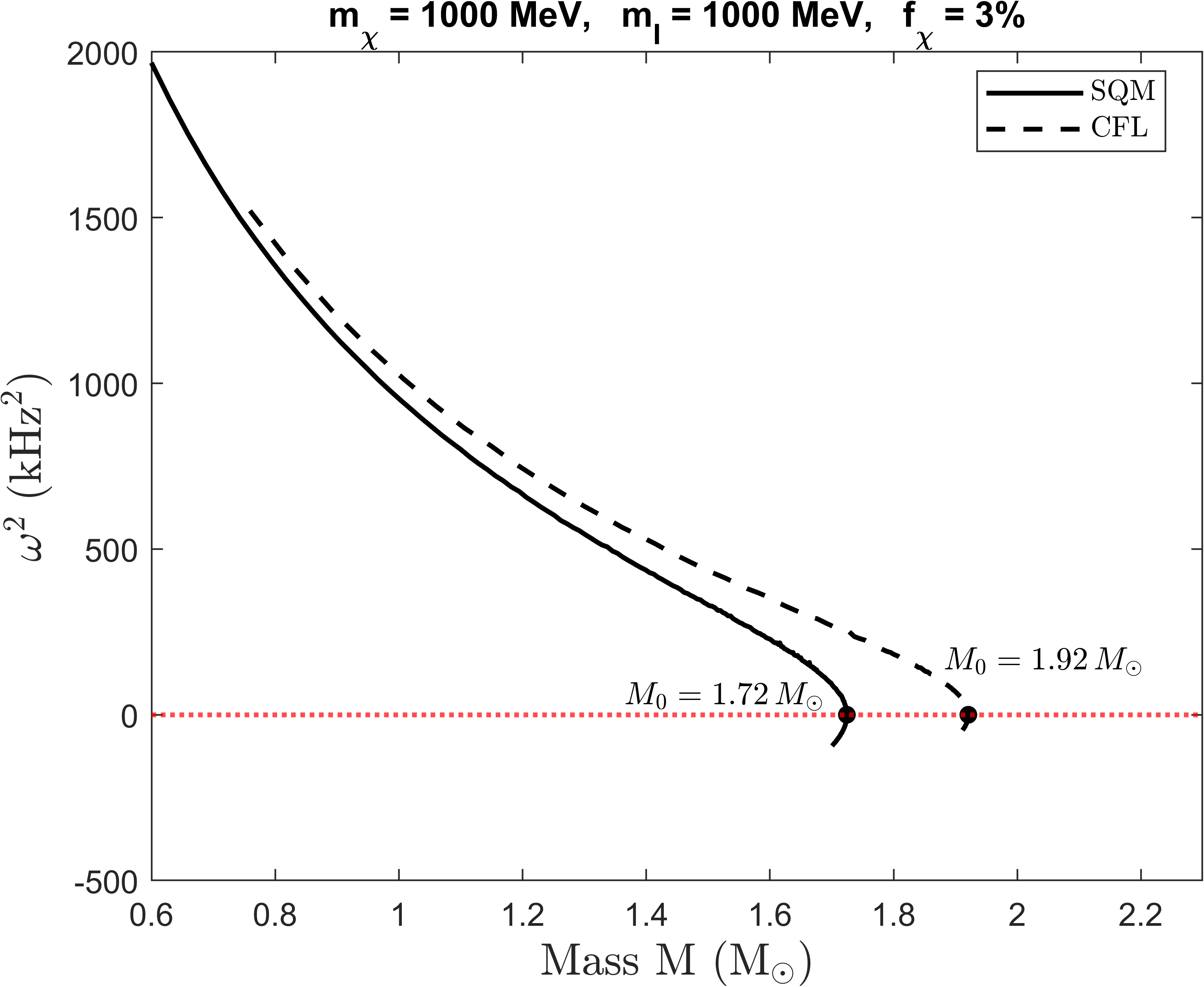}
        \caption{}
        \label{fig:S22_2}
    \end{subfigure}
    \hfill
    \begin{subfigure}{0.31\textwidth}
        \includegraphics[width=\linewidth]{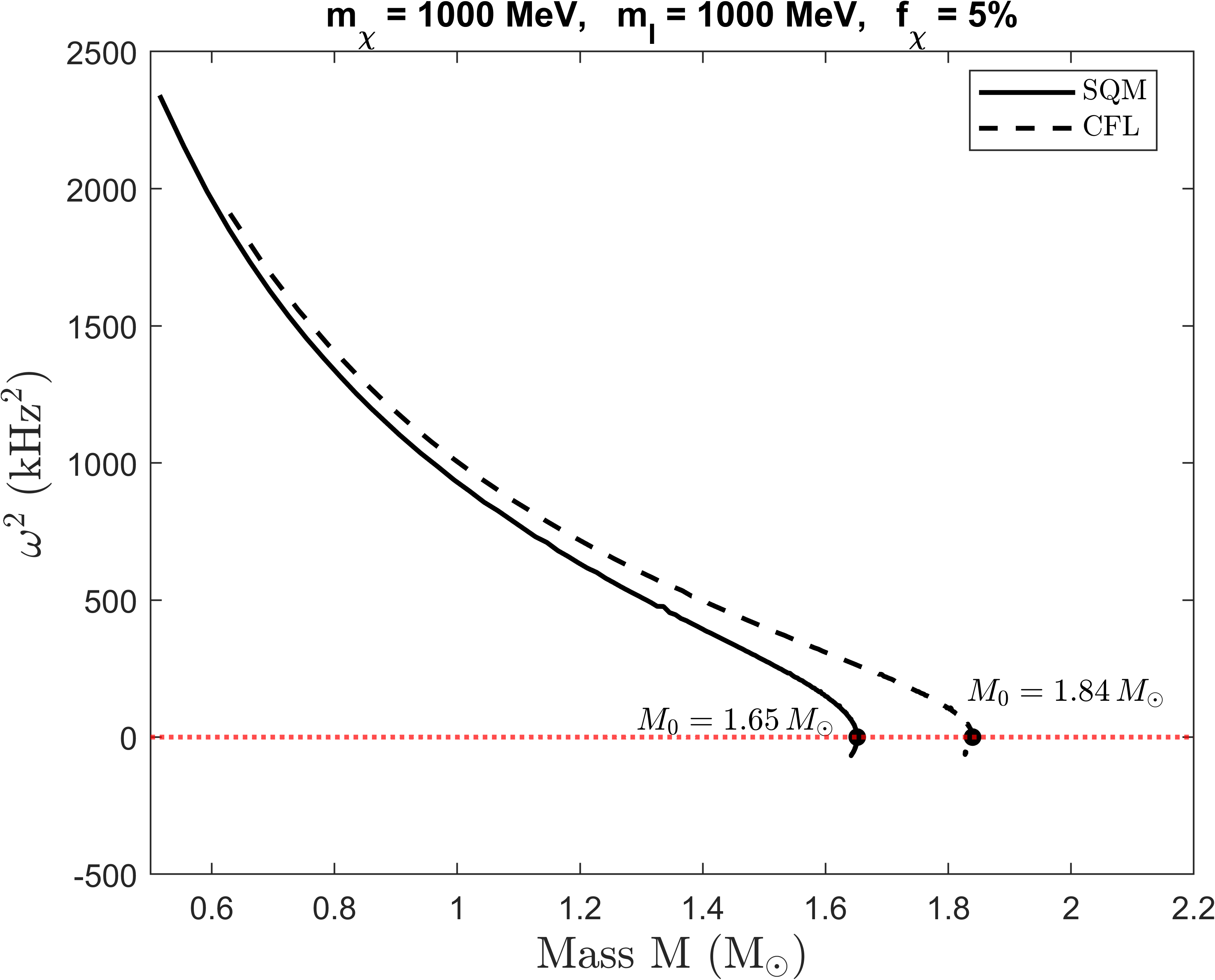}
        \caption{}
        \label{fig:S23_2}
    \end{subfigure}

    \caption{Squared zero-mode frequency as a function of gravitational
    mass for dark-matter-admixed quark stars with $m_I=1000$ MeV, for the
    indicated values of $m_\chi$ and $f_\chi$.}
    \label{fig:Stability_1000}
\end{figure*}

\clearpage

\renewcommand{\bibsection}{}
\section*{References}
\interlinepenalty=10000
\bibliographystyle{apsrev4-2}
\nocite{*}
\bibliography{references}

\end{document}